\documentclass[pdflatex,sn-mathphys-num]{sn-jnl}
\usepackage[T1]{fontenc}
\usepackage{graphicx}
\usepackage{amsmath,amssymb,amsfonts}
\usepackage{amsthm}
\usepackage{booktabs,array,tabularx,multirow}
\usepackage{algorithm}
\usepackage{algpseudocode}
\usepackage{listings}
\usepackage{pgfplots}
\pgfplotsset{compat=1.18}
\usepackage{siunitx}
\usepackage{url}
\usepackage{xcolor}
\hypersetup{hypertexnames=false}
\newcommand{\R}{\mathbb{R}}
\newcommand{\E}{\mathbb{E}}
\newcommand{\one}{\mathbf{1}}

\DeclareMathOperator{\tr}{tr}
\DeclareMathOperator{\diag}{diag}
\DeclareMathOperator{\rank}{rank}

\newtheorem{theorem}{Theorem}[section]
\newtheorem{proposition}[theorem]{Proposition}

\theoremstyle{remark}

\begin{document}
\title[Hamiltonian Updates for Quantum Finance]{Hamiltonian Updates for Quantum Finance:\\Symmetric Option Bounds and Portfolio Selection}

\author*[1]{\fnm{Reinaldo O.} \sur{Vianna}}
\email{reinaldo@fisica.ufmg.br}

\affil[1]{%
  \orgdiv{Departamento de Física, ICEx},
  \orgname{Universidade Federal de Minas Gerais},
  \orgaddress{%
    \street{Av. Pres. Antônio Carlos 6627},
    \city{Belo Horizonte},
    \postcode{31270-901},
    \state{Minas Gerais},
    \country{Brazil}
  }
}

\author[2]{\fnm{Diego L. B. } \sur{Ferreira}}

\affil[2]{%
  \orgdiv{Inter Science},
  \orgname{Banco Inter SA},
  \orgaddress{%
    \street{Av. Barbacena 1219},
    \city{Belo Horizonte},
    \postcode{30190-924},
    \state{Minas Gerais},
    \country{Brazil}
  }
}

\abstract{
We formulate moment-based bounds for European best-of options within the Hamiltonian Updates (HU) framework, offering a quadratic speed-up over classical semidefinite programs (SDPs). Congruence and trace normalization connect the Boyle–Lin SDP to density-matrix feasibility, alongside support reduction for singular moments. We derive both a conservative recovery and a permutation-symmetric recovery that require four observables and a two-dimensional correction for any number of assets. Ideal-oracle simulations across five strikes agree with MOSEK to within one cent under symmetric recovery. Because the method uses highly sparse matrices and requires a number of qubits that scales logarithmically with the number of assets, our results suggest it is a strong candidate for quantum implementation. We also present a discrete portfolio example to illustrate the QUBO version of HU in quantum finance.
}
\maketitle

\section{Introduction}
\label{sec:introduction}

In the financial market, valuing a derivative on several assets requires describing  both  their
individual risks and  their dependence. A fully specified
stochastic model provides a price through a discounted expectation, but its
answer inherits the assumptions used to specify the joint distribution.
An alternative is to use partial information, such as terminal means and
covariances, to calculate a bound that applies to every pricing distribution
consistent with that information. Boyle and Lin developed this approach for a
European call on the maximum of several assets \cite{boyle1997}.
The resulting quadratic-majorant problem admits a semidefinite programming
(SDP) formulation. Convex optimization subsequently became a broader tool
for relating option prices to observable information
\cite{bertsimas2002}; recent work revisits multi-asset bounds through generalized
moment problems and moment--sum-of-squares hierarchies \cite{henrion2023}.
Such bounds can complement a model-based quotation, expose the valuation
consequences of limited information, and provide a controlled financial
objective for testing new computational methods.

In this  paper, we  recast the Boyle--Lin SDP in the form of a quantum SDP,
namely, Hamiltonian Updates (HU) \cite{brandao2019}, which provides a quadratic speed-up over classical SDPs,
and study the quality of the financial bounds recovered from
an idealized simulation of that algorithm. Our main example uses moments
invariant under permutations of the underlying assets. This structure has
two distinct roles: it describes a financially interpretable homogeneous-risk
contract model, and it permits a sharper recovery of a feasible financial
matrix from an approximately feasible HU state. The distinction is central:
small residuals in the normalized SDP do not, by themselves, imply a
small monetary error after the solution is mapped back to the financial
variables. 
We also show how the portfolio selection problem \cite{markowitz1952, markowitz1959} can be straightforwardly recast as 
a Quadratic Unconstrained Binary Optimization (QUBO) problem in its HU version \cite{brandao2022}.

\subsection{A contract with equal initial exposures}
\label{subsec:contract-motivation}

Consider \(n\geq2\) underlying stocks denominated in the same currency.
Let \(S_i(t)\) be the price of stock \(i\) at time \(t\), with observed
inception price \(S_i(0)>0\). Fix a common reference investment amount \(A>0\),
a strike price \(K>0\), and a maturity time \(T>0\). The contract uses the fixed
exposures
\begin{equation}
 X_i(t)=A\,\frac{S_i(t)}{S_i(0)},\qquad i=1,\ldots,n,
 \label{eq:intro-exposures}
\end{equation}
so every position starts at \(X_i(0)=A\), independently of its nominal
share price. For the terminal vector
\(X(T)=(X_1(T),\ldots,X_n(T))^{\mathsf T}\), the cash-settled European
payoff is
\begin{equation}
 \Psi_K(X(T))
   =\left(\max_i X_i(T)-K\right)_+
   =A\left(\max_i\frac{S_i(T)}{S_i(0)}-\frac KA\right)_+,
 \label{eq:intro-contract}
\end{equation}
where \((u)_+=\max\{u,0\}\). There is one terminal observation and
settlement occurs at maturity. The holder participates in the best return
above the common threshold \(K/A-1\), without choosing the eventual
outperformer at inception. For \(K=A\), the payoff is \(A\) times the
largest positive return; for \(K=1.10A\), at least one stock must appreciate
by more than \(10\%\) to generate a positive payment. The reference amount
sets the payoff scale, rather than the option premium. Equal funding is
built into the contractual exposure \(A/S_i(0)\); it requires neither
rounding market prices nor purchasing every underlying position.

This specification has a documented market analogue. Goldman Sachs'
equity index-linked note documentation includes a supplemental payment
determined by the largest percentage appreciation among specified indices
\cite{goldman2008}. With unit participation, a single terminal observation,
and no additional cap or positive minimum, that option component has the
form of \eqref{eq:intro-contract} with \(K=A\). The principal repayment and
issuer credit exposure of the complete structured note are outside our
contract. This precedent supports the usefulness of normalized
best-performance payoffs; it does not assert that the risks of the cited
indices are identical. Appendix~\ref{app:contract} gives the complete
contract specification, its economic interpretation, and the connection
between the chosen risk model and the Boyle--Lin bound.

Equal initial funding and homogeneous risks are separate assumptions.
The latter is a parsimonious baseline for a deliberately selected group of
economically comparable exposures: assets in the same currency and market
or sector, with similar volatility, carry, and sensitivity to common shocks.
Shared conditions then supply a common source of uncertainty, while
asset-specific shocks allow different realized performances. This preserves
the financial reason for a best-of contract: the future outperformer is
unknown even when ex ante risk profiles are comparable.

For a concrete specification, assume non-dividend-paying assets and a
constant risk-free rate \(r\). Under a risk-neutral pricing measure
\(\mathbb Q\), let
\begin{equation}
 \frac{dX_i(t)}{X_i(t)}
 =r\,dt+\sigma\left(\sqrt{\varrho}\,dB_0(t)
          +\sqrt{1-\varrho}\,dB_i(t)\right),
 \qquad 0\leq\varrho<1,
 \label{eq:intro-factor-model}
\end{equation}
where \(B_0,B_1,\ldots,B_n\) are independent standard Brownian motions
under \(\mathbb Q\), \(\sigma>0\) is the common instantaneous return
volatility, and \(\varrho\) is the common pairwise instantaneous return
correlation. The loadings \(\sigma\sqrt{\varrho}\) and
\(\sigma\sqrt{1-\varrho}\) quantify shared and asset-specific risk,
respectively. Equal loadings allow distinct sample paths.

Write \(\mu=\mathbb E_{\mathbb Q}[X(T)]\) for the terminal mean vector and
\(\Sigma=\operatorname{Cov}_{\mathbb Q}(X(T))\) for its covariance matrix.
Let \(m=\mathbb E_{\mathbb Q}[X_i(T)]\) be the common terminal mean,
\(v=\operatorname{Var}_{\mathbb Q}(X_i(T))\) the common marginal variance,
and \(c=\operatorname{Cov}_{\mathbb Q}(X_i(T),X_j(T))\), \(i\ne j\),
the common cross-covariance. With \(\mathbf1_n\) the \(n\)-component
all-ones vector and \(I_n\) the \(n\times n\) identity matrix,
\begin{equation}
 \mu=m\mathbf1_n,\qquad
 \Sigma=(v-c)I_n+c\mathbf1_n\mathbf1_n^{\mathsf T},\qquad v>c\geq0.
 \label{eq:intro-homogeneous-moments}
\end{equation}
The covariance-to-variance ratio \(c/v\) is the correlation of terminal
position values and generally differs from \(\varrho\). The explicit
formulas for \(m,v,c\) and the resulting moment matrix are derived in
Appendix~\ref{app:contract}. Invariance under asset permutations is the
relevant symmetry; it is stronger than ordinary matrix symmetry under
transposition. Once the moments are specified, the financial SDP and its
symmetric recovery need that moment invariance, without requiring a
particular full distribution.

There is also a statistical reason to pool dependence parameters when
estimated differences are small relative to their uncertainty. Ledoit and
Wolf use a constant-correlation target for covariance shrinkage
\cite{ledoitwolf2004}. Their target retains individual variances and
therefore does not imply equal volatility or validate risk-neutral
calibration. Our homogeneous specification is an explicit approximation
to assess for the selected exposures and maturity. The numerical benchmark
is a controlled symmetric instance, rather than a calibration to the
index-linked product cited above. Appendix~\ref{app:contract} also explains
the treatment of common dividends and why heterogeneous risks require a
corresponding change of model.

\subsection{Quantum finance beyond variational portfolio optimization}
\label{subsec:literature}

Quantum finance includes stochastic modeling, optimization, and learning,
as summarized in the review of Herman et al.~\cite{herman2023}. An extensive
line of work uses quantum amplitude estimation to accelerate Monte Carlo
estimation of derivative prices under a specified probabilistic model.
Rebentrost, Gupt, and Bromley describe the preparation of distributions,
the encoding of payoffs, and the extraction of prices
\cite{rebentrost2018pricing}; Stamatopoulos et al.\ develop circuits for
vanilla, multi-asset, and path-dependent options \cite{stamatopoulos2020}.
The often-cited quadratic improvement concerns the dependence of the query
complexity on the target estimation error, under the required access and
state-preparation assumptions.

The same general approach has been applied to value at risk and conditional
value at risk \cite{woerner2019}, credit losses and economic capital
\cite{egger2021credit}, and counterparty-risk adjustments
\cite{alcazar2022,han2026}. Multi-option portfolio pricing
\cite{han2026} concerns a collection of contracts, rather than selection
of portfolio weights.
Further developments address early exercise using amplitude estimation and
Chebyshev interpolation \cite{miyamoto2022}, stochastic optimal stopping
\cite{doriguello2022}, and the generation of equity, interest-rate, and
credit scenarios within a quantum computation \cite{matsakos2024}.
Quantum gradient algorithms have also been investigated for the sensitivities
of derivative prices, or Greeks, which are important inputs to hedging and
market-risk analysis \cite{stamatopoulos2022}.

Other financial methods use different computational primitives.
Fontanela, Jacquier, and Oumgari map pricing partial differential equations
to imaginary-time evolution and approximate that evolution with variational
circuits \cite{fontanela2021}. Quantum generative adversarial networks have
been used to learn and load probability distributions for subsequent
financial computations \cite{zoufal2019}. Cherrat et al.\ formulate
derivative hedging through quantum reinforcement learning and quantum neural
networks \cite{cherrat2023}. Further applications include annealing models
of systemic financial instability \cite{orus2019} and variational quantum
classifiers for transaction fraud detection \cite{tudisco2024}.
These are relevant alternatives to amplitude
estimation alone, but their mathematical tasks differ from the SDP
feasibility problem considered here.

Portfolio optimization itself extends well beyond the quantum approximate
optimization algorithm (QAOA). Quantum linear-system methods have been
proposed for the mean--variance problem \cite{rebentrost2024portfolio}, and
quantum interior-point methods for constrained portfolio problems expressed
as second-order cone programs \cite{kerenidis2019}. Related interior-point
methods address general semidefinite optimization \cite{augustino2023}.
Quantum annealing has been studied for multi-period trading with transaction
costs and market impact \cite{rosenberg2016}, as well as for mean--variance
portfolio selection using reverse annealing \cite{venturelli2019}.
QAOA remains an important complementary approach, including versions
initialized from classical relaxations \cite{egger2021warm}. Thus our
motivation for using HU is to develop the convex-optimization branch of
quantum finance and its financial recovery procedures within an already
diverse algorithmic landscape.

The closest financial comparison is the work of Rebentrost et al.\ on
martingale asset pricing in incomplete markets
\cite{rebentrost2024martingale}. That work derives admissible price ranges
and martingale measures using quantum linear programming, zero-sum games,
simplex, and linear-system techniques. It establishes an important precedent
for treating quantum derivative valuation as optimization over admissible
models. Our input, optimization problem, and recovery map are different:
we use the Boyle--Lin moment-based SDP and derive its HU formulation.
Lim, Doriguello, and Rebentrost also study robust convex optimization with
a hybrid quantum-classical method \cite{lim2026}. Their financial example
is a robust linear program for portfolio returns; their semidefinite
example concerns structural design. Neither construction supplies the
moment-to-density-matrix transformation and symmetry-based financial
recovery developed below.

\subsection{Contribution and computational scope}
\label{subsec:contribution}

Quantum SDP solvers based on matrix multiplicative weights and Gibbs-state
preparation provide the algorithmic background
\cite{brandao2019}. Brand{\~a}o, Kueng, and Stilck Fran{\c{c}}a introduce the
HU formulation and apply it to semidefinite relaxations of quadratic
binary optimization \cite{brandao2022}. We use these closely related
formulations to connect a financial matrix problem to feasibility over
density matrices, while deriving the separating directions and
normalizations used in our implementation explicitly.

Our contribution consists of four connected steps. First, we give a
constructive transformation of the Boyle--Lin SDP using congruence,
positive semidefinite slack blocks, and a threshold-dependent trace bound.
Second, we specify the HU feasibility calls and the outer search, including
the consequences of approximate acceptance and a finite update budget.
Third, we derive financial recovery procedures and show how permutation
symmetry reduces the information needed for a substantially sharper repair.
Fourth, we supply transparent MATLAB code and compare the recovered
financial values against numerical MOSEK solutions of the same SDP.
The mathematical congruence is exact; its implementation uses ordinary
floating-point arithmetic throughout, with explicit numerical feasibility
checks.

For the three-asset benchmark and five strikes considered here, 
our quantum algorithm  yields symmetric
recoveries within one  cent of the numerical reference values.
This result quantifies the approximation of the Boyle--Lin upper bound.
It is not an error estimate relative to an observed market premium or to
the price under a fully specified lognormal model.
The conservative and symmetric recoveries are reported together so that
their different financial costs remain visible.
We also consider a small, fixed-cardinality version of the Markowitz
mean--variance problem \cite{markowitz1952}, illustrating the QUBO-oriented
HU method of Ref.~\cite{brandao2022}. Its continuous SDP value and its
rounded binary portfolio are assessed separately.

Our experiments simulate the ideal mathematical algorithm on a classical
computer. Gibbs states and expectation values are evaluated numerically
without shot noise, and no quantum circuit is executed. This setting
isolates the reformulation, update dynamics, and financial recovery.
State preparation, finite-sample estimation, circuit synthesis, and
hardware noise are deferred to subsequent work.
End-to-end resource studies for derivative pricing
\cite{chakrabarti2021}, portfolio interior-point methods
\cite{dalzell2023}, and HU for binary optimization \cite{henze2025}
show why numerical convergence alone is insufficient to establish
practical quantum advantage. The symmetry used here can also benefit a
classical solver; any future speed comparison must therefore include
classical methods exploiting the same structure.
The present evidence concerns attainable financial accuracy and observed
iteration counts for the stated ideal model.

The paper is organized as follows. Section~\ref{sec:hu} reviews HU; Sections~\ref{sec:formulation}
and~\ref{sec:recovery} derive the financial formulation and recovery;
Section~\ref{sec:numerical}  presents the numerical
results; Section~\ref{sec:portfolio} develops
the portfolio example, and  we conclude in Section~\ref{sec:conclusions}. Appendix~\ref{app:contract} develops the contract
and economic assumptions underlying the symmetric moment data.

\section{Hamiltonian Updates in the ideal computational model}
\label{sec:hu}

\subsection{Density-matrix feasibility and the separating oracle}

The common mathematical object in our two applications is the set of real
density matrices
\begin{equation}
 \mathcal D_N=\{\rho\in\mathbb R^{N\times N}:\rho=\rho^{\mathsf T},\;
 \rho\succeq0,\;\tr\rho=1\}.
 \label{eq:density-set}
\end{equation}
Real matrices are sufficient for the instances considered here. Given symmetric
matrices $B_j$, scalar thresholds $\beta_j$, and $\|B_j\|_{\mathrm{op}}\leq1$,
the exact feasibility question is whether
\begin{equation}
 \rho\in\mathcal D_N,\qquad
 \tr(B_j\rho)\leq\beta_j,\quad j=0,\ldots,m-1
 \label{eq:hu-feasibility}
\end{equation}
has a solution. We distinguish this problem from its relaxed acceptance test
\begin{equation}
 r(\rho):=\max_j\{\tr(B_j\rho)-\beta_j\}\leq\epsilon_H.
 \label{eq:weak-acceptance}
\end{equation}
The dimensionless parameter $\epsilon_H$ controls constraint violations in the
normalized problem. Its financial effect depends on the transformation and
recovery described below.

Matrix multiplicative weights and quantum Gibbs-state preparation provide the
underlying quantum-SDP framework~\cite{brandao2019}. The Hamiltonian Updates
(HU) formulation of Brand\~ao, Kueng, and Stilck Fran\c{c}a uses separating
observables to update a Gibbs state and applies this construction to
semidefinite relaxations of binary quadratic optimization~\cite{brandao2022}.
Our linear-constraint implementation is an instance of this framework, with
its step size and acceptance rule specified explicitly. 

For each new Boyle--Lin threshold call, initialize $H_0=0$ and
$\rho_0=I_N/N$. At iteration $t$, set
\begin{align}
 \rho_t&=\frac{\exp(-H_t)}{\tr\exp(-H_t)},
 \label{eq:gibbs-state}\\
 j_t&\in\arg\max_j\{\tr(B_j\rho_t)-\beta_j\}.
 \label{eq:violated-index}
\end{align}
If~\eqref{eq:weak-acceptance} holds, return $\rho_t$. Otherwise update
\begin{equation}
 H_{t+1}=H_t+hB_{j_t},\qquad h=\epsilon_H/8.
 \label{eq:hu-update}
\end{equation}
The first catalogue index resolves an exact tie. Adding the violated
observable to $H$ has the correct sign: the factor $\exp(-H)$ suppresses the
directions penalized by that observable. Replacing $B_{j_t}$ by
$B_{j_t}-\beta_{j_t}I_N$ produces the same normalized Gibbs state, since a
scalar shift of $H$ cancels in~\eqref{eq:gibbs-state}. The code therefore uses
the simpler update~\eqref{eq:hu-update}.


\subsection{A convergence bound and the meaning of an iteration cap}

The following elementary argument explains the updates and fixes the
dependence on the tolerance. It concerns exact mathematical expectations;
floating-point validation is addressed separately.

\begin{proposition}[Potential decrease for a violated constraint]
\label{prop:hu-descent}
Suppose $\sigma$ satisfies~\eqref{eq:hu-feasibility}, $\rho_t$ is given
by~\eqref{eq:gibbs-state}, and
$\tr(B_{j_t}\rho_t)>\beta_{j_t}+\epsilon_H$. For $0<h\leq1$,
\begin{equation}
 D(\sigma\|\rho_{t+1})-D(\sigma\|\rho_t)
 \leq-h\epsilon_H+h^2,
 \label{eq:potential-decrease}
\end{equation}
where $D(\sigma\|\rho)=\tr[\sigma(\log\sigma-\log\rho)]$.
Consequently, if $0<\epsilon_H\leq1$ and $h=\epsilon_H/8$, an exact feasible
instance cannot sustain more than
\begin{equation}
 \frac{64\log N}{7\epsilon_H^2}
 \label{eq:hu-horizon}
\end{equation}
violating updates from $H_0=0$.
\end{proposition}

\begin{proof}
Write $B=B_{j_t}$ and $Z_t=\tr\exp(-H_t)$. The Gibbs identity gives
\[
 D(\sigma\|\rho_{t+1})-D(\sigma\|\rho_t)
 =h\tr(B\sigma)+\log(Z_{t+1}/Z_t).
\]
The Golden--Thompson inequality and functional calculus imply
\[
 \frac{Z_{t+1}}{Z_t}
 \leq\tr(\rho_t e^{-hB})
 \leq1-h\tr(B\rho_t)+h^2.
\]
For the last inequality, the scalar Taylor remainder on $[-1,1]$ is bounded
by $e^h-1-h\leq h^2$ for $0\leq h\leq1$.
Using $\log u\leq u-1$, exact feasibility of $\sigma$, and the violated
constraint yields~\eqref{eq:potential-decrease}.
For $h=\epsilon_H/8$ the decrease is at least $7\epsilon_H^2/64$.
Initially $D(\sigma\|I_N/N)=\log N-S(\sigma)\leq\log N$, and relative
entropy is nonnegative, which proves~\eqref{eq:hu-horizon}.
\end{proof}

The bound is a sufficient worst-case guarantee, not the iteration budget
used in our experiments. Each feasibility call has a prescribed finite
cap. If no accepted state is found within that cap, exhaustion alone is
inconclusive. We next describe the independent evidence used to distinguish
a numerically detected infeasible problem from an unresolved call.

\subsection{An infeasibility witness and three possible outcomes}

Let $c_j\geq0$ count the updates using constraint $j$ in the current call,
and let $C_{\mathrm{tot}}=\sum_j c_j>0$. Define
\begin{equation}
 W=\sum_j\frac{c_j}{C_{\mathrm{tot}}}
       (B_j-\beta_j I_N).
 \label{eq:infeasibility-witness}
\end{equation}
If $W\succ0$, the exact problem~\eqref{eq:hu-feasibility} is infeasible:
every feasible density matrix would satisfy $\tr(W\rho)\leq0$, whereas
$\tr(W\rho)\geq\lambda_{\min}(W)>0$. This argument uses only nonnegative
weights and the catalogue, not an assumption about convergence of the
trajectory.

The implemented classifications are:
\begin{enumerate}
 \item \texttt{accepted}: the maximum computed residual is at most
       $\epsilon_H$;
 \item \texttt{numerically\_infeasible}: acceptance fails and the computed
       minimum eigenvalue of $W$ exceeds
       $10^{-11}\max\{1,\|W\|_{\mathrm{op}}\}$;
 \item \texttt{unknown}: neither condition holds when the update budget
       is exhausted.
\end{enumerate}
The witness is evaluated at the terminal state. Its numerical threshold is
a floating-point diagnostic, not an interval-arithmetic proof. Counts
belong to a single catalogue and call; they are not combined across
different objective thresholds.

An accepted $\epsilon_H$-feasible state and a positive exact-infeasibility
witness can coexist. The relaxed and exact feasible sets are different.
The implementation retains both findings and gives weak acceptance
priority. This distinction is particularly important when interpreting
the outer search in Section~\ref{sec:formulation}.

Algorithm~\ref{alg:hu-call} summarizes a call from $H=0$. The terminal
witness is recorded even when acceptance takes priority.
\begin{algorithm}[tbp]
\caption{One HU feasibility call }
\label{alg:hu-call}
\begin{algorithmic}[1]
\Require Catalogue $(B_j,\beta_j)$, tolerance $\epsilon_H$, update cap $T_{\max}$,
         numerical threshold $\tau=10^{-11}$
\State $H\gets0$, $c_j\gets0$ for all $j$, $h\gets\epsilon_H/8$
\For{$t=0,\ldots,T_{\max}$}
  \State $\rho\gets\exp(-H)/\tr\exp(-H)$
  \State $j\gets\min\arg\max_k\{\tr(B_k\rho)-\beta_k\}$
  \State $r\gets\tr(B_j\rho)-\beta_j$
  \State \textbf{if} $r\leq\epsilon_H$ or $t=T_{\max}$ \textbf{then break}
  \State $H\gets H+hB_j$, \quad $c_j\gets c_j+1$
\EndFor
\State $C_{\mathrm{tot}}\gets\sum_jc_j$, \quad $W\gets0$
\State \textbf{if} $C_{\mathrm{tot}}>0$ \textbf{then}
       $W\gets\sum_j(c_j/C_{\mathrm{tot}})(B_j-\beta_jI_N)$
\State $\mathsf{infeas}\gets
       [\lambda_{\min}(W)>\tau\max\{1,\|W\|_{\mathrm{op}}\}]$
\State $s\gets\texttt{unknown}$
\State \textbf{if} $\mathsf{infeas}$ \textbf{then}
       $s\gets\texttt{numerically\_infeasible}$
\State \textbf{if} $r\leq\epsilon_H$ \textbf{then} $s\gets\texttt{accepted}$
\State \Return $\rho,H,c,t,r,s,\mathsf{infeas}$
\end{algorithmic}
\end{algorithm}

\subsection{Scope of the ideal simulation}

In a quantum realization, access to Gibbs-state preparations and
expectation estimates replaces explicit storage of $\rho$; quantum search
can assist the identification of a violated constraint~\cite{brandao2019,brandao2022}.
Here, those operations are evaluated by dense linear algebra in ordinary
double precision. There is no simulated measurement noise, no variational
ansatz, and no circuit compilation. ``Ideal'' refers to this mathematical
oracle model; it does not mean that the corresponding physical operations
have zero cost.

The number of HU updates is therefore an algorithmic convergence statistic,
not a gate count or a quantum runtime estimate. Gibbs preparation, access to
the input matrices, expectation estimation, and final readout remain relevant
even for noiseless hardware. The non-asymptotic analysis of quantum SDP
methods by Henze et al.~\cite{henze2025} illustrates why favorable convergence
or asymptotic dimension dependence does not by itself establish a practical
quantum advantage. Our experiments assess the numerical accuracy of the
financial reformulation and recovery within the stated ideal model.

\section{The Boyle--Lin problem and its HU formulation}
\label{sec:formulation}

\subsection{A quadratic upper bound from moment information}

Let $X=(X_1(T),\ldots,X_n(T))^{\mathsf T}$ denote the terminal values of the
contractual positions introduced in Section~\ref{sec:introduction}. Expectations
in this section are under the chosen pricing measure. For strike $K>0$, set
$z=X/K$, $d=n+1$, and $\xi=(z^{\mathsf T},1)^{\mathsf T}$. With
$\mu=\mathbb E[X]$ and $\Sigma=\operatorname{Cov}(X)$, the augmented moment
matrix is
\begin{equation}
 G_K=\mathbb E[\xi\xi^{\mathsf T}]
 =\begin{pmatrix}
  (\Sigma+\mu\mu^{\mathsf T})/K^2&\mu/K\\
  \mu^{\mathsf T}/K&1
 \end{pmatrix}.
 \label{eq:moment-matrix}
\end{equation}
The main construction below assumes $G_K\succ0$, as holds for the numerical
data in this article. Section~\ref{sec:singular-moments} extends it to
singular $G_K\succeq0$ by first restricting to the range of the moment matrix.

The normalized best-of payoff is $\max\{0,z_1-1,\ldots,z_n-1\}$.
For $i=1,\ldots,n$, define
\begin{equation}
 D_i=e_de_d^{\mathsf T}
       -\tfrac12(e_ie_d^{\mathsf T}+e_de_i^{\mathsf T}),
 \label{eq:payoff-matrices}
\end{equation}
where $e_i$ is a canonical basis vector.
Then $\xi^{\mathsf T}D_i\xi=1-z_i$. A symmetric quadratic form
$q_Q(z)=\xi^{\mathsf T}Q\xi$ majorizes the payoff globally if
\begin{equation}
 Q\succeq0,\qquad Q+D_i\succeq0\quad(i=1,\ldots,n).
 \label{eq:financial-constraints}
\end{equation}
These conditions are also necessary for the respective quadratic
polynomials to be nonnegative on all of $\mathbb R^n$. Nonnegativity with
last homogeneous coordinate equal to one extends to nonzero last
coordinates by scaling and to a zero last coordinate by continuity.

For positive-definite moment data, the Boyle--Lin semidefinite upper-bound
problem~\cite{boyle1997} is
\begin{align}
 p_K^\star&=\min_{Q=Q^{\mathsf T}}\tr(G_KQ)
       &&\text{subject to }Q\succeq0,\quad Q+D_i\succeq0,
 \label{eq:boyle-lin-sdp}\\
 U_K^\star&=K e^{-rT}p_K^\star.
 \label{eq:monetary-bound}
\end{align}
For every feasible $Q$, $K e^{-rT}\tr(G_KQ)$ bounds the discounted expected
payoff from above. This is a quadratic-majorant bound obtained from moments.
It is neither a forecast of the realized payoff nor necessarily the exact
price under a fully specified lognormal model. In particular, requiring
global majorization on $\mathbb R^n$ does not use the additional restriction
$X\geq0$ and need not produce the sharpest bound available with that support
information.

The matrix $Q=I_d$ is strictly feasible: on the affected two-dimensional
subspace, $I_d+D_i$ has minimum eigenvalue $(3-\sqrt2)/2>0$.
Furthermore, when $G_K\succ0$ and $Q\succeq0$,
$\tr(G_KQ)\geq\lambda_{\min}(G_K)\tr Q$.
Thus the feasible sublevel set below $\tr G_K$ is compact, the minimum is
attained, and strict feasibility is available. These properties establish
a well-posed reference optimization problem independently of HU.

\subsection{Whitening by an exact mathematical congruence}

Take an invertible upper Cholesky factor $S$ satisfying
$S^{\mathsf T}S=G_K$, and set
\begin{equation}
 J=S^{-1},\qquad Y_0=SQS^{\mathsf T},\qquad
 E_i=SD_iS^{\mathsf T}.
 \label{eq:whitening-map}
\end{equation}
Congruence preserves positive semidefiniteness, and
\begin{equation}
 \tr(G_KQ)=\tr Y_0,\qquad
 Q+D_i\succeq0\ \Longleftrightarrow\ Y_0+E_i\succeq0.
 \label{eq:whitening-equivalence}
\end{equation}
Consequently, the objective is exactly a trace in the mathematical model.
For an objective threshold $\theta$, the decision problem becomes
\begin{equation}
 Y_0\succeq0,\qquad Y_0+E_i\succeq0,\qquad \tr Y_0\leq\theta.
 \label{eq:whitened-threshold}
\end{equation}

The word ``exact'' describes the equivalence of these mathematical problems.
The MATLAB implementation computes \texttt{chol(G)} and linear solves in double
precision. It reports the relative factorization residual and
$\|J^{\mathsf T}G_KJ-I_d\|_{\mathrm{op}}$, and independently checks the
recovered matrices in~\eqref{eq:financial-constraints}. 

\subsection{Positive semidefinite blocks and trace normalization}

Introduce the $n$ slack matrices $Y_i=Y_0+E_i$ and define
\begin{equation}
 c_S=\sum_{i=1}^n\tr E_i,\qquad
 R(\theta)=(n+1)\theta+c_S.
 \label{eq:trace-radius}
\end{equation}
If~\eqref{eq:whitened-threshold} holds, then
\begin{equation}
 \sum_{i=0}^n\tr Y_i=(n+1)\tr Y_0+c_S\leq R(\theta).
 \label{eq:block-trace}
\end{equation}
For $R(\theta)>0$, let
$\omega=R(\theta)-\sum_{i=0}^n\tr Y_i\geq0$ and form
\begin{equation}
 X_{\mathrm{lift}}=\operatorname{diag}(Y_0,Y_1,\ldots,Y_n,\omega),
 \qquad \rho=X_{\mathrm{lift}}/R(\theta)\in\mathcal D_N,
 \qquad N=(n+1)d+1.
 \label{eq:density-lift}
\end{equation}
The scalar $\omega$ enforces trace normalization; it has no interpretation
as an additional financial asset. 
Since $d=n+1$, the Gibbs state acts on a space of dimension
$N=(n+1)^2+1$. Its state register can therefore be encoded using
\begin{equation}
 q(n)=\left\lceil\log_2\bigl((n+1)^2+1\bigr)\right\rceil
     =2\log_2(n+1)+O(1)=O(\log n)
 \label{eq:gibbs-qubits}
\end{equation}
qubits: the three-asset instance has $N=17$ and requires five state qubits.
This counts the register representing $\rho$, not ancillary qubits for
purification, Gibbs-state preparation, arithmetic, or expectation estimation.
For non-power-of-two $N$, an isometry $V_{\rm enc}:\mathbb C^N\to
(\mathbb C^2)^{\otimes q(n)}$ embeds the state as
$V_{\rm enc}\rho V_{\rm enc}^{\dagger}$ with support restricted to the
encoded subspace. Simply padding $H$ with zero eigenvalues and taking
the Gibbs state on the full qubit space would give nonzero weight to
unused basis states and change the normalization. The logarithmic state
register size alone does not bound state-preparation or oracle costs.

Let $\mathcal E_i(A)$ insert a $d\times d$ matrix $A$ into diagonal block
$i$ of an otherwise zero $N\times N$ matrix. Define coordinate probes
\begin{equation}
 F_{aa}=e_ae_a^{\mathsf T},\qquad
 F_{ab}=e_ae_b^{\mathsf T}+e_be_a^{\mathsf T}\quad(a<b).
 \label{eq:coordinate-probes}
\end{equation}
All have operator norm one. In particular,
$\tr(F_{ab}E_i)=2(E_i)_{ab}$ for $a<b$.
The complete catalogue specifying the lifted Boyle-Lin  feasibility problem with objective
$\tr(\rho B_0)\leq \beta_0$, and inequalities  $ \tr (\rho B_{i,ab,\varsigma}) \leq \beta_{i,ab,\varsigma} + \epsilon_H$ is
\begin{align}
 B_0&=\mathcal E_0(I_d),&\qquad \beta_0&=\theta/R,
 \label{eq:objective-catalogue}\\
 B_{i,ab,\varsigma}&=\varsigma\,[\mathcal E_i(F_{ab})-\mathcal E_0(F_{ab})],
 &\beta_{i,ab,\varsigma}&=\frac{\varsigma\,\tr(F_{ab}E_i)}{R},
 \quad \varsigma\in\{-1,1\}.
 \label{eq:equality-catalogue}
\end{align}
The disjoint block supports imply $\|B_j\|_{\mathrm{op}}=1$.
The two signs ($\varsigma$) enforce each matrix equality when the tolerance ($\epsilon_H$) vanishes.
There are
\begin{equation}
 m=1+nd(d+1)
 \label{eq:catalogue-size}
\end{equation}
scalar inequalities. Our three-asset problem therefore has a $4\times4$
financial variable, a $17\times17$ density matrix, and $61$ inequalities.

\begin{theorem}[Equivalence at a fixed threshold]
\label{thm:exact-lift}
Assume $G_K\succ0$ and $R(\theta)>0$. The financial problem
\eqref{eq:financial-constraints} with $\tr(G_KQ)\leq\theta$ is feasible if
and only if~\eqref{eq:hu-feasibility} is feasible with the
catalogue~\eqref{eq:objective-catalogue}--\eqref{eq:equality-catalogue}.
\end{theorem}

\begin{proof}
The forward construction is~\eqref{eq:whitening-map}--\eqref{eq:density-lift}.
Conversely, take any feasible $\rho$ and let $Y_i=R\rho_{ii}$, where
$\rho_{ii}$ is its $i$th principal block. These matrices are positive
semidefinite. The paired coordinate inequalities give $Y_i-Y_0=E_i$
entry by entry, and the objective inequality gives $\tr Y_0\leq\theta$.
Hence $Q=JY_0J^{\mathsf T}$ is financially feasible with the required
objective. Off-block entries of $\rho$ do not affect any constraint;
pinching to the prescribed diagonal blocks preserves positivity, trace,
and all catalogue expectations.
\end{proof}

This lifting adds variables but does not relax the original SDP. Its
approximation error enters through nonzero HU tolerance ($\epsilon_H$) and numerical
arithmetic, followed by the financial recovery.

\subsection{The implemented threshold domain and outer search}

For a uniformly normalized catalogue, the implementation additionally
requires $|\beta_j|\leq1$. Write
$d_{\max}=\max_{i,a\leq b}|\tr(F_{ab}E_i)|$. A sufficient domain is
\begin{equation}
 \theta\geq\theta_{\mathrm{dom}}
 :=\max\left\{0,\frac{d_{\max}-c_S}{n+1},-\frac{c_S}{n}\right\},
 \qquad R(\theta)>0.
 \label{eq:threshold-domain}
\end{equation}
The second term ensures $R\geq d_{\max}$; the third ensures
$R\geq\theta$. This is an implementation domain restriction, not a
financial lower bound on $p_K^\star$. The exact equivalence theorem does
not require this additional restriction; it belongs to the chosen
normalization convention in the implementation.

For an independent experiment, initialize $a=\theta_{\mathrm{dom}}$,
$b=\tr G_K$, and retain $Q=I_d$ as a feasible financial incumbent.
First test $\theta=b$; thereafter test $\theta=(a+b)/2$.
Each accepted call updates $b=\theta$, applies both recoveries from
Section~\ref{sec:recovery}, and retains the best financial matrix for each
recovery separately. A nonaccepted call with a positive numerical
infeasibility witness updates $a=\theta$. An \texttt{unknown} call stops
the search. Every new call in the final experiment starts at $H=0$.

The final configuration stops when $K(b-a)\leq0.001$, after at most $30$
midpoint calls, or after five midpoint calls without a cumulative
improvement of at least $10^{-6}$ dollars in either retained financial
objective. The width $K(b-a)$ is measured before discounting. The code
also records the actual stop reason and every call's update budget.

Because acceptance is based on~\eqref{eq:weak-acceptance}, the search
interval is \emph{not} a guaranteed bracket of the exact SDP optimum.
In particular, $b$ can be an accepted threshold below that optimum, and
the width tolerance does not certify a monetary optimality gap.
The reported financial outputs are the separately recovered feasible
matrices, not the midpoint or either search endpoint. Comparisons with
MOSEK are numerical comparisons with the same original
problem~\eqref{eq:boyle-lin-sdp}.

\subsection{Singular moment matrices: support reduction and global recovery}
\label{sec:singular-moments}

Singular moments can arise from deterministic exposures or exact linear
dependence between terminal positions. They do not invalidate the
quadratic-majorant bound, but they prevent invertible whitening in the
full space. Indeed, for $x\in\mathbb R^n$ and $t\in\mathbb R$,
\begin{equation}
 \begin{aligned}
 \begin{pmatrix}x\\t\end{pmatrix}^{\!\mathsf T}
 G_K\begin{pmatrix}x\\t\end{pmatrix}
 &=\frac{x^{\mathsf T}\Sigma x}{K^2}
   +\left(t+\frac{\mu^{\mathsf T}x}{K}\right)^2,\\
 k:=\rank G_K&=1+\rank\Sigma.
 \end{aligned}
 \label{eq:singular-rank}
\end{equation}
Thus $G_K\succ0$ is equivalent to $\Sigma\succ0$. An invertible congruence
preserves rank, so it cannot transform a rank-$k<d$ matrix into $I_d$.
Nor does an objective threshold control the full-space trace: for
$v\in\ker G_K$, adding $t vv^{\mathsf T}$ to any feasible $Q$ preserves
all PSD inequalities and the objective while making the trace arbitrarily
large as $t\to\infty$.

Choose orthonormal range and kernel bases,
\begin{equation}
 G_K=U\Lambda U^{\mathsf T},\qquad
 U^{\mathsf T}U=I_k,\qquad \Lambda\succ0,\qquad
 [U\ V]^{\mathsf T}[U\ V]=I_d,
 \label{eq:singular-spectral}
\end{equation}
where $V$ has $d-k$ columns and $G_KV=0$. For a distribution compatible
with these moments,
$\mathbb E[(v^{\mathsf T}\xi)^2]=v^{\mathsf T}G_Kv=0$ for every
$v\in\ker G_K$. Applying this identity to a basis of the kernel gives
\begin{equation}
 \xi\in\operatorname{Ran}G_K,\qquad
 \xi=U\zeta,\qquad \mathbb E[\zeta\zeta^{\mathsf T}]=\Lambda.
 \label{eq:singular-support}
\end{equation}
This is an exact support restriction implied by the moments, rather than
an approximation obtained by discarding small eigenvalues.

Set $\widetilde D_i=U^{\mathsf T}D_iU$. The reduced financial SDP is
\begin{equation}
 \widetilde p_K=\min_{\widetilde Q=\widetilde Q^{\mathsf T}}
 \left\{\tr(\Lambda\widetilde Q):
 \widetilde Q\succeq0,\quad
 \widetilde Q+\widetilde D_i\succeq0\quad(i=1,\ldots,n)\right\}.
 \label{eq:singular-reduced-sdp}
\end{equation}
Every globally feasible $Q$ compresses to the reduced feasible matrix
$U^{\mathsf T}QU$ with the same objective. Conversely, a reduced feasible
$\widetilde Q$ bounds the payoff on the support in
\eqref{eq:singular-support}, because
$\zeta^{\mathsf T}\widetilde D_i\zeta=\xi^{\mathsf T}D_i\xi=1-z_i$.
It therefore already supplies the valid financial upper bound
$Ke^{-rT}\tr(\Lambda\widetilde Q)$ for every compatible distribution.
The reduced minimum is attained: a sufficiently large multiple of $I_k$
is strictly feasible, and $\Lambda\succ0$ makes PSD objective sublevel
sets compact. However, $U\widetilde Q U^{\mathsf T}$ alone need not
satisfy the original global inequalities outside that support.

\subsubsection{Whitening and HU within the reduced space}

Whitening is now invertible in dimension $k$:
\begin{equation}
 Y_0=\Lambda^{1/2}\widetilde Q\Lambda^{1/2},\qquad
 E_i^{\rm red}=\Lambda^{1/2}\widetilde D_i\Lambda^{1/2},\qquad
 \tr Y_0=\tr(\Lambda\widetilde Q).
 \label{eq:singular-whitening}
\end{equation}
For a threshold $\theta$, introduce $Y_i=Y_0+E_i^{\rm red}\succeq0$.
Choose a positive radius satisfying
\begin{equation}
 R_{\rm red}>0,\qquad
 R_{\rm red}\geq(n+1)\theta+\sum_{i=1}^n\tr E_i^{\rm red}.
 \label{eq:singular-radius}
\end{equation}
The scalar padding block and the signed coordinate catalogue are then
constructed exactly as in~\eqref{eq:density-lift}--\eqref{eq:equality-catalogue},
with $d$ replaced by $k$, $E_i$ by $E_i^{\rm red}$, and $R$ by $R_{\rm red}$.
The dimensions become
\begin{equation}
 N_{\rm red}=(n+1)k+1,\qquad
 m_{\rm red}=1+nk(k+1),\qquad
 q_{\rm red}=\left\lceil\log_2\bigl((n+1)k+1\bigr)\right\rceil.
 \label{eq:singular-dimensions}
\end{equation}
There are still $n$ payoff pieces; only their matrix block size decreases.
If $|\beta_j|\leq1$ is desired, enlarge $R_{\rm red}$ to dominate
$|\theta|$ and all $|\tr(F_{ab}E_i^{\rm red})|$. A strictly positive
radius is required even if the right-hand side of
\eqref{eq:singular-radius} is zero. The proof of
Theorem~\ref{thm:exact-lift} now gives exact threshold equivalence
between the \emph{reduced} SDP and its density-matrix lift.

\subsubsection{Global completion and the distinction between minimum and infimum}

For singular data, interpret the full-space value as
\begin{equation}
 p_K^{\rm inf}=\inf\left\{\tr(G_KQ):
 Q\succeq0,\quad Q+D_i\succeq0\quad(i=1,\ldots,n)\right\}.
 \label{eq:singular-full-infimum}
\end{equation}
The next construction connects the support-valid reduced bound to a
globally feasible matrix with an arbitrarily small objective increase.

\begin{proposition}[Global completion for singular moment data]
\label{prop:singular-completion}
Let $\widetilde Q$ be feasible for~\eqref{eq:singular-reduced-sdp} and
let $\delta>0$. Define $C_i^{\rm ker}=U^{\mathsf T}D_iV$ and
$F_i^{\rm ker}=V^{\mathsf T}D_iV$. For
\begin{equation}
 \begin{aligned}
 t&\geq\max_{1\leq i\leq n}
 \left(\|F_i^{\rm ker}\|_{\mathrm{op}}
       +\frac{\|C_i^{\rm ker}\|_{\mathrm{op}}^2}{\delta}\right),\\
 Q_{\delta,t}&=U(\widetilde Q+\delta I_k)U^{\mathsf T}+tVV^{\mathsf T},
 \end{aligned}
 \label{eq:singular-completion}
\end{equation}
$Q_{\delta,t}$ satisfies all original financial PSD inequalities, and
\begin{equation}
 \tr(G_KQ_{\delta,t})=\tr(\Lambda\widetilde Q)+\delta\tr\Lambda.
 \label{eq:singular-completion-cost}
\end{equation}
Consequently, $p_K^{\rm inf}=\widetilde p_K$.
\end{proposition}

\begin{proof}
The nonnegative choice of $t$ gives $Q_{\delta,t}\succeq0$.
In the basis $[U\ V]$, the matrix $Q_{\delta,t}+D_i$ has blocks
\[
 \begin{pmatrix}
 A_i&C_i^{\rm ker}\\
 (C_i^{\rm ker})^{\mathsf T}&tI_{d-k}+F_i^{\rm ker}
 \end{pmatrix},\qquad
 A_i=\widetilde Q+\widetilde D_i+\delta I_k\succeq\delta I_k.
\]
Its Schur complement is positive semidefinite because
\[
 tI_{d-k}+F_i^{\rm ker}-(C_i^{\rm ker})^{\mathsf T}A_i^{-1}C_i^{\rm ker}
 \succeq
 \left(t-\|F_i^{\rm ker}\|_{\mathrm{op}}
       -\frac{\|C_i^{\rm ker}\|_{\mathrm{op}}^2}{\delta}\right)I_{d-k}
 \succeq0.
\]
The kernel term has zero objective cost since $G_KV=0$.
Compression gives $\widetilde p_K\leq p_K^{\rm inf}$, while applying
the completion to a reduced minimizer and sending $\delta\downarrow0$
gives the reverse inequality.
\end{proof}

The added monetary cost is $Ke^{-rT}\delta\tr\Lambda$, although the
sufficient kernel coefficient $t$ can grow as $1/\delta$. Equality of
optimal values does not guarantee attainment in the original space.
For $\theta>p_K^{\rm inf}$, a reduced minimizer and sufficiently small
$\delta$ give a globally feasible point at that threshold. At
$\theta=p_K^{\rm inf}$, the reduced problem is feasible but the original
one need not be. Thus full-space threshold equivalence cannot be inferred
from equality of the infimum and the reduced minimum.

\subsubsection{Approximate HU output and implementation scope}

An accepted reduced HU state still requires recovery from its approximate
linear constraints. With $Y_0=R_{\rm red}\rho_{00}$, the conservative
argument of Section~\ref{sec:recovery} gives
\begin{equation}
 \eta_{\rm red}=\frac{k+1}{2}R_{\rm red}\epsilon_H,\qquad
 \widetilde Q_{\rm safe}
 =\Lambda^{-1/2}(Y_0+\eta_{\rm red}I_k)\Lambda^{-1/2}.
 \label{eq:singular-safe}
\end{equation}
This matrix is reduced-feasible and has objective
$\tr Y_0+k\eta_{\rm red}$. If a global matrix is required, apply
Proposition~\ref{prop:singular-completion} to $\widetilde Q_{\rm safe}$.
The resulting bound satisfies
\begin{equation}
 Ke^{-rT}\tr(G_KQ_{\delta,t})
 \leq Ke^{-rT}\left[
 \theta+R_{\rm red}\epsilon_H\left(1+\frac{k(k+1)}2\right)
 +\delta\tr\Lambda\right].
 \label{eq:singular-safe-bound}
\end{equation}
The $\epsilon_H$ correction repairs approximate compatibility; the
$\delta$ correction enables a global completion. These have distinct roles.

This extension is mathematical. The reported experiments and the supplied
production implementation use positive-definite moment data. A future
singular implementation must justify the rank from its model and check
the support factorization numerically. Removing a small positive eigenvalue changes
the input moments and is not an exact support reduction. Likewise,
simply substituting a pseudoinverse for $S^{-1}$ would omit the
range--kernel coupling and the global-completion requirement above.

\section{Financial recovery and permutation symmetry}
\label{sec:recovery}

\subsection{Why weak feasibility requires financial recovery}

For an accepted HU state, decode its principal blocks as
\begin{equation}
 Y_i=R\rho_{ii},\qquad
 \Delta_i=Y_i-Y_0-E_i,\qquad
 Q_{\mathrm{raw}}=JY_0J^{\mathsf T}.
 \label{eq:raw-decode}
\end{equation}
Although $Q_{\mathrm{raw}}\succeq0$ in the ideal model,
\begin{equation}
 Q_{\mathrm{raw}}+D_i=J(Y_i-\Delta_i)J^{\mathsf T}
 \label{eq:raw-defect}
\end{equation}
need not be positive semidefinite. Moreover, weak acceptance implies only
$\tr Y_0\leq\theta+R\epsilon_H$. A raw objective below the MOSEK reference
therefore need not violate weak duality; it can come from a matrix that
fails the financial constraints. The recovery step constructs the matrix
whose objective is ultimately reported.

\subsection{Conservative recovery from residual bounds}

The opposite-sign inequalities in~\eqref{eq:equality-catalogue} imply
\begin{equation}
 |(\Delta_i)_{aa}|\leq R\epsilon_H,\qquad
 |(\Delta_i)_{ab}|\leq R\epsilon_H/2\quad(a\ne b).
 \label{eq:entrywise-defects}
\end{equation}
The factor $1/2$ comes from the off-diagonal probe convention.
Since $\Delta_i$ is symmetric, its maximum absolute row sum bounds its
operator norm, giving
\begin{equation}
 \|\Delta_i\|_{\mathrm{op}}\leq
 \eta:=\frac{d+1}{2}R\epsilon_H.
 \label{eq:conservative-eta}
\end{equation}
Consequently $Y_0+E_i+\eta I_d=Y_i-\Delta_i+\eta I_d\succeq0$.

\begin{proposition}[Conservative financial recovery]
\label{prop:conservative-recovery}
In the exact mathematical model, any accepted state produces the feasible
financial matrix
\begin{equation}
 Q_{\mathrm{con}}=Q_{\mathrm{raw}}+\eta JJ^{\mathsf T},
 \label{eq:conservative-matrix}
\end{equation}
with normalized objective and upper estimate
\begin{align}
 \tr(G_KQ_{\mathrm{con}})&=\tr Y_0+d\eta,
 \label{eq:conservative-cost}\\
 \tr(G_KQ_{\mathrm{con}})&\leq
 \theta+R\epsilon_H\left[1+\frac{d(d+1)}2\right].
 \label{eq:conservative-ceiling}
\end{align}
\end{proposition}

The proof follows from~\eqref{eq:conservative-eta}, congruence, and
$J^{\mathsf T}G_KJ=I_d$. Multiplication by $Ke^{-rT}$ converts the
objectives to monetary units. For $d=4$, the coefficient multiplying
$R\epsilon_H$ in~\eqref{eq:conservative-ceiling} is $11$.
Thus a small normalized tolerance need not imply a comparably small
financial error. This recovery intentionally uses the uniform bound
\eqref{eq:conservative-eta}; we do not replace it by a sharper
instance-dependent residual correction when reporting the conservative
column.

\subsection{Permutation averaging and four coefficients}

Now specialize to the symmetric three-asset benchmark. Let $U_\pi$ permute
the first three coordinates and fix the fourth. The assumption
\begin{equation}
 U_\pi G_KU_\pi^{\mathsf T}=G_K\quad(\pi\in S_3)
 \label{eq:permutation-invariance}
\end{equation}
is stronger than ordinary matrix symmetry under transposition. Averaging
the raw matrix gives
\begin{equation}
 \overline Q=\frac16\sum_{\pi\in S_3}U_\pi Q_{\mathrm{raw}}U_\pi^{\mathsf T}
 =\begin{pmatrix}
 a&b&b&c\\ b&a&b&c\\ b&b&a&c\\ c&c&c&d_0
 \end{pmatrix},
 \label{eq:permutation-average}
\end{equation}
where
\begin{equation}
 a=\frac13\sum_{i=1}^3(Q_{\mathrm{raw}})_{ii},\quad
 b=\frac16\sum_{\substack{i,j\leq3\\i\ne j}}(Q_{\mathrm{raw}})_{ij},\quad
 c=\frac13\sum_{i=1}^3(Q_{\mathrm{raw}})_{i4},\quad
 d_0=(Q_{\mathrm{raw}})_{44}.
 \label{eq:four-coefficients}
\end{equation}
The letters $a,b,c,d_0$ here are coefficients of the averaged financial
matrix.
This operation preserves positive semidefiniteness and the objective:
$\tr(G_K\overline Q)=\tr(G_KQ_{\mathrm{raw}})$.
It preserves financial feasibility when already present because
permutations simply relabel the $D_i$. Averaging alone does not repair
an infeasible raw matrix.

Define
\begin{equation}
 P_\perp=\begin{pmatrix}I_3-\mathbf1\mathbf1^{\mathsf T}/3&0\\0&0\end{pmatrix},
 \quad
 L=\begin{pmatrix}1&0\\1&0\\1&0\\0&1\end{pmatrix},
 \quad
 A=\begin{pmatrix}s&c\\c&d_0\end{pmatrix},
 \quad s=\frac{a+2b}{3},\quad\alpha_0=a-b.
 \label{eq:symmetric-decomposition}
\end{equation}
Then $\overline Q=\alpha_0P_\perp+LAL^{\mathsf T}$.
The projector $P_\perp$ acts on differences between assets; $L$ spans
the common-asset and constant coordinates. Its columns are not normalized:
$L^{\mathsf T}L=\operatorname{diag}(3,1)$.
For the finite-Hamiltonian ideal Gibbs state, $Q_{\mathrm{raw}}\succ0$,
so $\alpha_0>0$ and $A\succ0$; the implementation checks these conditions.

We replace the transverse coefficient by any $\alpha>0$ and add a
positive collective correction $Z\succeq0$:
\begin{equation}
 Q_{\mathrm{sym}}(\alpha,Z)=\alpha P_\perp+L(A+Z)L^{\mathsf T}.
 \label{eq:symmetric-family}
\end{equation}
There is no requirement that $\alpha\geq\alpha_0$: reducing the
transverse coefficient can lower the financial cost while retaining
positive definiteness.

\subsection{Schur complement and the least-cost collective correction}

For each asset, write $v_i=e_i-\mathbf1/3$ in the asset coordinates,
where $\mathbf1^{\mathsf T}v_i=0$ and $\|v_i\|^2=2/3$.
Eliminating the transverse block $\alpha I_2$ of
$Q_{\mathrm{sym}}+D_i$ subtracts $\|v_i\|^2/(4\alpha)=1/(6\alpha)$
from the constant-coordinate coefficient. Hence, for every $i=1,2,3$,
\begin{equation}
 Q_{\mathrm{sym}}(\alpha,Z)+D_i\succeq0
 \quad\Longleftrightarrow\quad F(\alpha)+Z\succeq0,
 \qquad
 F(\alpha)=\begin{pmatrix}
 s&c-1/6\\ c-1/6&d_0+1-1/(6\alpha)
 \end{pmatrix}.
 \label{eq:financial-schur}
\end{equation}
For example, this follows directly by writing an asset-coordinate vector
as a zero-sum component plus a common component and completing the square
in the zero-sum component. The factor $1/6$ is tied to the nonorthonormal
convention for $L$ in~\eqref{eq:symmetric-decomposition}.

Let
\begin{equation}
 C=L^{\mathsf T}G_KL\succ0,\qquad w_\perp=\tr(G_KP_\perp)>0.
 \label{eq:recovery-weights}
\end{equation}
For fixed $\alpha$, the least expensive positive correction solves
\begin{equation}
 \min_{Z\succeq0,\;F(\alpha)+Z\succeq0}\tr(CZ).
 \label{eq:collective-repair-problem}
\end{equation}
For a symmetric matrix $M$, let $M_+$ denote its positive spectral part.

\begin{proposition}[Optimal collective correction at fixed transverse coefficient]
\label{prop:collective-repair}
Set $V(\alpha)=C^{1/2}F(\alpha)C^{1/2}$. A minimizer
of~\eqref{eq:collective-repair-problem} is
\begin{equation}
 Z_\star(\alpha)=C^{-1/2}[-V(\alpha)]_+C^{-1/2},
 \qquad \tr(CZ_\star)=\tr[-V(\alpha)]_+.
 \label{eq:optimal-collective-correction}
\end{equation}
\end{proposition}

\begin{proof}
Put $W=C^{1/2}ZC^{1/2}$. The constraints become $W\succeq0$ and
$V+W\succeq0$, and the objective is $\tr W$.
If $\Pi_-$ is the spectral projector onto the negative eigenspace of
$V$, every feasible $W$ satisfies
\[
 \tr W\geq\tr(\Pi_-W)\geq-\tr(\Pi_-V)=\tr(-V)_+.
\]
The candidate $W=(-V)_+$ attains equality and is feasible since
$V+(-V)_+=V_+\succeq0$.
\end{proof}

The remaining scalar minimization is
\begin{equation}
 \min_{\alpha>0}\phi(\alpha),\qquad
 \phi(\alpha)=\alpha w_\perp+\tr[-C^{1/2}F(\alpha)C^{1/2}]_+.
 \label{eq:scalar-recovery}
\end{equation}
The omitted contribution $\tr(CA)$ is independent of $\alpha$.
Define explicitly the limiting collective matrix and the second
coordinate vector in $\mathbb R^2$ by
\begin{equation}
 F_\infty:=\lim_{\alpha\to\infty}F(\alpha)
 =\begin{pmatrix}s&c-1/6\\c-1/6&d_0+1\end{pmatrix},
 \qquad e_2=(0,1)^{\mathsf T}.
 \label{eq:limiting-collective-matrix}
\end{equation}
Then $F(\alpha)=F_\infty-e_2e_2^{\mathsf T}/(6\alpha)$.
The scalar objective is convex. Indeed, set $q=C^{1/2}e_2$. The identity
$\tr M_+=\max_{0\preceq T\preceq I_2}\tr(TM)$ expresses
$\phi$ as a supremum of functions of the form
\[
 \alpha w_\perp-\tr(TC^{1/2}F_\infty C^{1/2})
       +\frac{q^{\mathsf T}Tq}{6\alpha},
\]
each convex for $\alpha>0$.
Moreover $\phi(\alpha)\to+\infty$ at both endpoints $0$ and $+\infty$,
because $q\ne0$ and $w_\perp>0$. Thus an interior minimum exists.

The code brackets this minimum by geometric expansion and applies
\texttt{fminbnd} to the variable $\log\alpha$, evaluating only
$2\times2$ eigendecompositions. The logarithmic coordinate enforces
positivity and preserves unimodality. The resulting recovery minimizes
the cost within the family~\eqref{eq:symmetric-family} with the given
$A$; it does not independently solve the entire original SDP.
Its objective relative to the raw source decomposes as
\begin{equation}
 \tr(G_KQ_{\mathrm{sym}})-\tr(G_KQ_{\mathrm{raw}})
 = (\alpha-\alpha_0)w_\perp
   +\tr[-C^{1/2}F(\alpha)C^{1/2}]_+.
 \label{eq:recovery-cost-decomposition}
\end{equation}
This explains why exploiting the symmetry can produce a much smaller
financial correction than the uniform conservative estimate.

\subsection{Symmetric recovery and four-observable readout for any number of assets}
\label{sec:general-symmetric-recovery}

The preceding construction extends to every $n\geq2$. The essential
property is invariance of $G_K$ under all asset permutations; the
three-asset case is not required. We give the general formulas explicitly
so that the recovery can be implemented without a new SDP or an
enumeration of the $n!$ permutations. In this subsection $d=n+1$,
$G_K\succ0$, and $Q_{\mathrm{raw}}\succeq0$ is the decoded financial
matrix. The singular-data extension in Section~\ref{sec:singular-moments}
uses support reduction before whitening; inverse square roots below
are only taken for positive-definite collective weights.

\subsubsection{A transverse subspace and a two-dimensional collective block}

The permutation average has the form
\begin{equation}
 \overline Q_n=
 \begin{pmatrix}
 (a_n-b_n)I_n+b_n\one_n\one_n^{\mathsf T}&c_n\one_n\\
 c_n\one_n^{\mathsf T}&d_0
 \end{pmatrix},
 \label{eq:general-permutation-average}
\end{equation}
where the four coefficients are obtained directly from the entries of
$Q_{\mathrm{raw}}$:
\begin{align}
 a_n&=\frac1n\sum_{i=1}^n(Q_{\mathrm{raw}})_{ii},&
 b_n&=\frac1{n(n-1)}\sum_{\substack{i,j\leq n\\i\ne j}}
              (Q_{\mathrm{raw}})_{ij},\nonumber\\
 c_n&=\frac1n\sum_{i=1}^n(Q_{\mathrm{raw}})_{i,d},&
 d_0&=(Q_{\mathrm{raw}})_{d,d}.
 \label{eq:general-four-coefficients}
\end{align}
These are financial-matrix coefficients, independently of the symbols
used for the input moments. Positivity and the moment objective are
preserved by the average, exactly as for $n=3$.

Define
\begin{align}
 P_{\perp,n}&=\begin{pmatrix}
 I_n-\one_n\one_n^{\mathsf T}/n&\mathbf0_n\\
 \mathbf0_n^{\mathsf T}&0
 \end{pmatrix},&
 L_n&=\begin{pmatrix}\one_n&\mathbf0_n\\0&1\end{pmatrix},\nonumber\\
 A_n&=\begin{pmatrix}s_n&c_n\\c_n&d_0\end{pmatrix},&
 s_n&=\frac{a_n+(n-1)b_n}{n},\qquad\alpha_{0,n}=a_n-b_n.
 \label{eq:general-symmetric-decomposition}
\end{align}
Here $\mathbf0_n$ is the zero vector in $\mathbb R^n$.
Then $\overline Q_n=\alpha_{0,n}P_{\perp,n}+L_nA_nL_n^{\mathsf T}$,
with $\alpha_{0,n}\geq0$ and $A_n\succeq0$.
The transverse subspace has dimension $n-1$, but all of its directions
share the same coefficient. The collective block has dimension two
for every $n$, and $L_n^{\mathsf T}L_n=\operatorname{diag}(n,1)$.

For $\alpha>0$ and $Z\succeq0$, consider
\begin{equation}
 Q_{\mathrm{sym},n}(\alpha,Z)
   =\alpha P_{\perp,n}+L_n(A_n+Z)L_n^{\mathsf T}.
 \label{eq:general-symmetric-family}
\end{equation}
Since $e_i=\one_n/n+v_i$ with $\|v_i\|^2=(n-1)/n$,
the transverse Schur complement subtracts $(n-1)/(4n\alpha)$
from the constant-coordinate coefficient. Thus all $n$ financial
constraints are equivalent to the same $2\times2$ inequality:
\begin{equation}
 \begin{gathered}
 Q_{\mathrm{sym},n}(\alpha,Z)+D_i\succeq0
 \quad\Longleftrightarrow\quad F_n(\alpha)+Z\succeq0,\\
 F_n(\alpha)=\begin{pmatrix}
 s_n&c_n-1/(2n)\\
 c_n-1/(2n)&d_0+1-(n-1)/(4n\alpha)
 \end{pmatrix}.
 \end{gathered}
 \label{eq:general-financial-schur}
\end{equation}
For clarity, in the orthonormal common direction $\one_n/\sqrt n$,
the unrepaired collective Schur block is
\[
 \begin{pmatrix}
 n s_n&\sqrt n\,c_n-1/(2\sqrt n)\\
 \sqrt n\,c_n-1/(2\sqrt n)&d_0+1-(n-1)/(4n\alpha)
 \end{pmatrix}.
\]
Congruence by $\operatorname{diag}(1/\sqrt n,1)$ gives $F_n(\alpha)$
and transforms the collective correction to $Z$. This fixes both
normalization factors in~\eqref{eq:general-financial-schur}.

\begin{proposition}[Symmetric financial recovery for arbitrary $n\geq2$]
\label{prop:general-symmetric-recovery}
Assume $G_K\succ0$ is invariant under asset permutations and
$Q_{\mathrm{raw}}\succeq0$. Set
\begin{equation}
 C_n=L_n^{\mathsf T}G_KL_n\succ0,\qquad
 w_n=\tr(G_KP_{\perp,n})>0.
 \label{eq:general-recovery-weights}
\end{equation}
For the moment parameters $m,v,c$ of
\eqref{eq:intro-homogeneous-moments}, these known weights can be formed
directly, without multiplying large matrices:
\begin{equation}
 C_n=\begin{pmatrix}
 [n(v-c)+n^2(c+m^2)]/K^2&nm/K\\
 nm/K&1
 \end{pmatrix},\qquad
 w_n=\frac{(n-1)(v-c)}{K^2}.
 \label{eq:general-explicit-weights}
\end{equation}
Here $c$ is the input covariance, whereas $c_n$ in $A_n$ is the
recovered matrix coefficient.
For every $\alpha>0$, the matrix
\begin{equation}
 Z_{\star,n}(\alpha)=C_n^{-1/2}
   [-C_n^{1/2}F_n(\alpha)C_n^{1/2}]_+C_n^{-1/2}
 \label{eq:general-collective-correction}
\end{equation}
makes~\eqref{eq:general-symmetric-family} financially feasible. It
minimizes the collective correction cost for that $\alpha$, and
\begin{align}
 \tr\!\bigl(G_KQ_{\mathrm{sym},n}(\alpha,Z_{\star,n})\bigr)
 &=\tr(C_nA_n)+\phi_n(\alpha),\nonumber\\
 \phi_n(\alpha)&=\alpha w_n+
   \tr[-C_n^{1/2}F_n(\alpha)C_n^{1/2}]_+.
 \label{eq:general-recovery-objective}
\end{align}
The scalar function $\phi_n$ is convex on $(0,\infty)$ and attains
an interior minimum.
\end{proposition}

\begin{proof}
The transverse and collective decomposition proves positivity of
$Q_{\mathrm{sym},n}$, while~\eqref{eq:general-financial-schur} reduces
the remaining constraints to a single collective repair.
Proposition~\ref{prop:collective-repair} applies with $C_n,F_n$.
For convexity, put
\[
 F_{n,\infty}=\begin{pmatrix}s_n&c_n-1/(2n)\\
                       c_n-1/(2n)&d_0+1\end{pmatrix},\qquad
 \kappa_n=\frac{n-1}{4n}>0.
\]
Then $F_n(\alpha)=F_{n,\infty}-\kappa_ne_2e_2^{\mathsf T}/\alpha$.
The variational positive-part argument following
\eqref{eq:limiting-collective-matrix} applies with $1/6$ replaced by
$\kappa_n$. Since $C_n\succ0$ and $w_n>0$, $\phi_n$ diverges at
both endpoints of $(0,\infty)$; hence its minimum is attained.
\end{proof}

The optimized value multiplied by $Ke^{-rT}$ is the recovered monetary
bound. For a fixed source $A_n$, evaluating the scalar objective and
its optimal correction requires only $2\times2$ eigendecompositions,
irrespective of $n$. At $n=3$, $1/(2n)=\kappa_n=1/6$, recovering
all preceding formulas. For $n=1$, no transverse subspace remains:
the financial matrix is already $2\times2$, and the same positive-part
repair applies to $Q_{\mathrm{raw}}+D_1$ without an $\alpha$ search.
Only its three independent matrix entries need to be read out.

\subsubsection{Four state observables for two or more assets}

Let $T_a^{(n)},T_b^{(n)},T_c^{(n)},T_d^{(n)}$ be the symmetric
$d\times d$ matrices specified by
\begin{align}
 T_a^{(n)}&=\operatorname{diag}(I_n/n,0),&
 T_d^{(n)}&=e_de_d^{\mathsf T},\nonumber\\
 (T_b^{(n)})_{ij}&=\frac1{n(n-1)}\quad(i,j\leq n,\ i\ne j),&
 (T_c^{(n)})_{i,d}&=(T_c^{(n)})_{d,i}=\frac1{2n}\quad(i\leq n),
 \label{eq:financial-probes}
\end{align}
with all unspecified entries zero. On the lifted space, define
\begin{equation}
 O_\ell^{(n)}=R\mathcal E_0(J^{\mathsf T}T_\ell^{(n)}J),
 \qquad \ell\in\{a,b,c,d\}.
 \label{eq:financial-observables}
\end{equation}
The decoding identity $Q_{\mathrm{raw}}=RJ\rho_{00}J^{\mathsf T}$
then gives
\begin{equation}
 (a_n,b_n,c_n,d_0)=
 \bigl(\tr(O_a^{(n)}\rho),\tr(O_b^{(n)}\rho),
       \tr(O_c^{(n)}\rho),\tr(O_d^{(n)}\rho)\bigr).
 \label{eq:four-readouts}
\end{equation}
For $n=3$ these reduce to the probes with diagonal weights $1/3$,
asset off-diagonal weights $1/6$, and asset--constant weights $1/6$.

The recovery can therefore be implemented in three transparent steps:
read the four coefficients; construct $A_n,C_n,w_n$ and minimize
$\phi_n$; then evaluate~\eqref{eq:general-recovery-objective} and apply
the monetary conversion. Full state tomography is not intrinsically
required, and a scalar bound can be output without storing every entry
of the recovered $(n+1)\times(n+1)$ matrix. The number of distinct
readout functionals and the dimension of the collective repair are
independent of the number of assets. Their norms, precision requirements,
and sampling costs can nevertheless depend on $n$ and on the conditioning
of the moments, as can the preceding HU computation.

This is an analytic extension of the recovery, with the same exact
mathematical feasibility guarantee for each $n\geq2$ under the stated
hypotheses. The numerical experiments and the supplied production
recovery routine in this article remain specialized to $n=3$; no
larger-asset numerical performance claim is inferred from the extension.




\section{Numerical results for the symmetric Boyle--Lin problem}
\label{sec:numerical}

\subsection{Data and independent computational protocols}

We use the three-asset benchmark with strikes $K\in\{30,35,40,45,50\}$ \cite{boyle1997},
maturity $T=1$, interest rate $r=0.10$, and terminal moment data
\begin{equation}
 \mu=44.21\one_3,\qquad
 \Sigma=19.16I_3+164.88\one_3\one_3^{\mathsf T}.
 \label{eq:benchmark-data}
\end{equation}
The marginal variance is therefore $184.04$ and every cross-covariance
is $164.88$. These numbers are rounded moments of the homogeneous
lognormal model with $A=40$, volatility $\sigma=0.30$, and Brownian
correlation $\varrho=0.90$. Before rounding, its parameters in
\eqref{eq:intro-homogeneous-moments} are
\begin{equation}
 m=Ae^{rT},\qquad
 v=A^2e^{2rT}(e^{\sigma^2T}-1),\qquad
 c=A^2e^{2rT}(e^{\varrho\sigma^2T}-1).
 \label{eq:benchmark-lognormal-moments}
\end{equation}
These prescribed, rounded benchmark moments are held fixed
in every calculation, including the MOSEK reference. This is an
illustrative homogeneous-risk instance, not a calibration to observed
market quotes. The lifted problem has dimension $N=17$ and $m=61$
inequalities. All reported financial values include discounting.

Table~\ref{tab:hu-protocols} gives the two independent configurations.
Each strike and every new threshold call start with $H_0=0$, hence
$\rho_0=I_{17}/17$. The refined configuration does not inherit a
Hamiltonian, search interval, or incumbent from the baseline. Both use
the same moment data, constraint order, HU step $\epsilon_H/8$, and
financial recovery formulas. Within each configuration, the best
conservative and symmetric objectives are retained separately over the
accepted calls; their final matrices need not originate in the same call.

\begin{table}[t]
\caption{Independent HU configurations. The width criterion concerns
the undiscounted search variable and is not a certified optimality gap.}
\label{tab:hu-protocols}
\centering
\begin{tabular}{lrr}
\toprule
Parameter & Baseline & Refined \\
\midrule
$\epsilon_H$ & $0.1$ & $0.01$ \\
Maximum updates per call & $2\,000$ & $120\,000$ \\
Stop when $K(b-a)\leq$ & $0.01$ & $0.001$ \\
Maximum midpoint bisections & $30$ & $30$ \\
Plateau patience (midpoint calls) & $5$ & $5$ \\
Minimum cumulative improvement (dollars) & $10^{-6}$ & $10^{-6}$ \\
\bottomrule
\end{tabular}
\end{table}

The plateau counter resets when either retained financial objective
improves by at least $10^{-6}$ dollars relative to its recorded anchor;
five consecutive midpoint calls without such a cumulative improvement
stop the search. An unresolved HU call also stops the search. As explained
in Section~\ref{sec:formulation}, weak acceptance can occur at a threshold
below the exact SDP optimum. We therefore report recovered financial
matrices, rather than interpreting the final threshold interval as an
optimality certificate. MOSEK solves the original financial SDP after the
HU search and supplies no initialization or oracle information to HU.

\subsection{Financial values and comparison with MOSEK}

Table~\ref{tab:boyle-lin-prices} reports the complete five-strike
comparison, and can be reproduced with the accompanying MATLAB code.  The conservative recovery improves substantially under the
refined configuration, but its excess over the numerical MOSEK value
still ranges from $9.10\%$ to $31.48\%$. This is consistent with the
uniform residual correction in~\eqref{eq:conservative-ceiling}: it is a
robust mathematical recovery rule whose cost can be large in financial
units. The symmetry-based recovery has a much smaller correction cost.

\begin{table}[t]
\caption{Discounted upper-bound values in dollars. Conservative and symmetric
refer to the two recoveries of Section~\ref{sec:recovery}. The MOSEK column
is the numerical reference for the same moment SDP.}
\label{tab:boyle-lin-prices}
\centering
\small
\setlength{\tabcolsep}{3.5pt}
\begin{tabular}{rrrrrr}
\toprule
 & & \multicolumn{2}{c}{$\epsilon_H=0.1$}
 & \multicolumn{2}{c}{$\epsilon_H=0.01$} \\
\cmidrule(lr){3-4}\cmidrule(lr){5-6}
$K$ & MOSEK & Conservative & Symmetric & Conservative & Symmetric \\
\midrule
30 & 19.464357 & 31.775098 & 19.465004 & 21.236516 & 19.464400 \\
35 & 15.533121 & 27.068435 & 15.556978 & 17.125819 & 15.534140 \\
40 & 11.947198 & 23.331013 & 12.068612 & 13.435604 & 11.948465 \\
45 &  8.915352 & 23.838309 &  9.075592 & 10.469703 &  8.923868 \\
50 &  6.608744 & 27.525409 &  6.751312 &  8.689089 &  6.617926 \\
\bottomrule
\end{tabular}
\end{table}

For the refined symmetric recovery, the differences from MOSEK at
$K=30,35,40,45,50$ are, respectively,
$0.000043$, $0.001019$, $0.001267$, $0.008517$, and $0.009182$ dollars.
All five are below one cent, with relative differences between
$0.00022\%$ and $0.13893\%$. This level of agreement supports the
usefulness of the reformulation and recovery on this benchmark.

\begin{figure}[t]
\centering
\includegraphics[width=\linewidth]{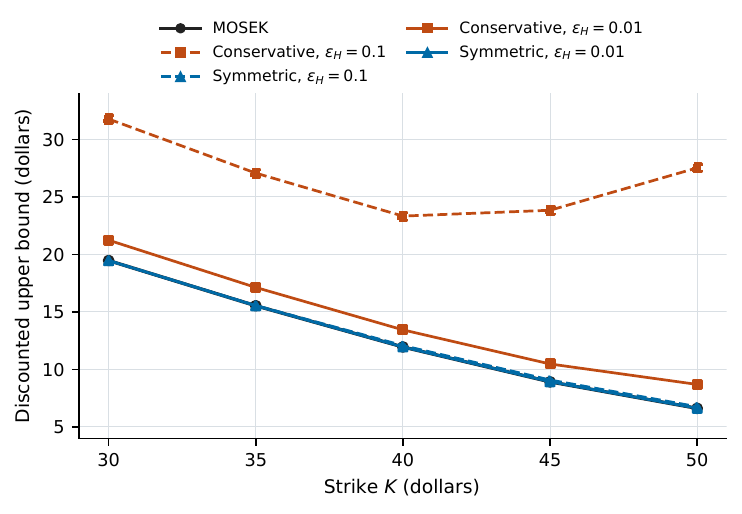}
\caption{Recovered discounted upper bounds and the MOSEK reference.
The symmetric curves lie close to the reference; the conservative
correction is more expensive, especially in the baseline configuration.
Lines connect the five computed strikes only.}
\label{fig:boyle-lin-prices}
\end{figure}

\begin{figure}[t]
\centering
\includegraphics[width=\linewidth]{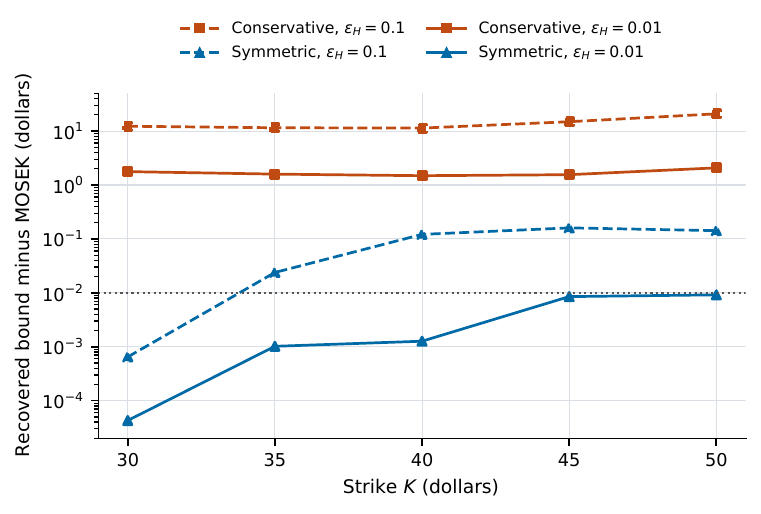}
\caption{Positive differences between recovered bounds and the numerical
MOSEK reference, on a logarithmic scale. The horizontal line marks
$0.01$~dollar. These are empirical reference differences, not rigorous
primal--dual gap certificates.}
\label{fig:boyle-lin-gaps}
\end{figure}

Figures~\ref{fig:boyle-lin-prices} and~\ref{fig:boyle-lin-gaps} separate
the financial values from their much smaller reference differences.
For example, the baseline symmetric value is already close to MOSEK at
$K=30$, whereas the largest baseline relative difference is $2.157\%$
at $K=50$. The refined configuration reduces the symmetric difference
at every strike. Since the tolerance, update budget, and stopping width
all change together, this comparison measures the complete refined
protocol; it does not isolate the effect of $\epsilon_H$ alone.

\subsection{Computational work and scope of the evidence}

Table~\ref{tab:boyle-lin-work} gives the recorded work. Each search first
tests its upper threshold, so the number of HU calls is one greater than
the number of bisections. All refined searches finish after $18$
bisections and $19$ HU calls, with $K(b-a)$ between $0.000680$ and
$0.000874$. The baseline finishes after $15$ bisections except at
$K=35$, where the plateau rule stops after $12$ bisections with width
$0.050865$. None of these completed searches stops with an unresolved
HU call or reaches the $30$-bisection cap.

\begin{table}[t]
\caption{Recorded bisections, HU Hamiltonian updates, and elapsed HU-loop
time. The refined configuration uses $18$ bisections at every strike.
Times include checkpoint operations and are classical simulation times.}
\label{tab:boyle-lin-work}
\centering
\small
\setlength{\tabcolsep}{4pt}
\begin{tabular}{rrrrrr}
\toprule
 & \multicolumn{3}{c}{$\epsilon_H=0.1$}
 & \multicolumn{2}{c}{$\epsilon_H=0.01$} \\
\cmidrule(lr){2-4}\cmidrule(lr){5-6}
$K$ & Bisections & Updates & Time (s) & Updates & Time (s) \\
\midrule
30 & 15 & 15\,876 & 0.937 & 1\,242\,657 & 247.605 \\
35 & 12 & 12\,473 & 0.692 & 1\,374\,372 & 354.406 \\
40 & 15 & 17\,872 & 0.994 & 1\,132\,455 & 311.253 \\
45 & 15 & 17\,333 & 0.895 &   962\,105 & 263.556 \\
50 & 15 & 16\,714 & 0.790 & 1\,481\,468 & 410.465 \\
\bottomrule
\end{tabular}
\end{table}

Across the refined five-strike experiment there are $95$ HU calls and
$6\,193\,057$ Hamiltonian updates. The recorded $6\,193\,152$ oracle
evaluations count one evaluation before any update and one after each
update; each evaluation checks the entire catalogue in this classical
simulation. Of the $95$ calls, $64$ are accepted and $31$ terminate with
a positive numerical infeasibility witness without acceptance. As
described in Section~\ref{sec:hu}, weak acceptance and a witness for the
zero-tolerance problem are logically compatible; acceptance takes
precedence in the implemented outer search.


The experiment establishes a concrete finite-dimensional simulation of
the proposed HU reformulation and shows the financial benefit of using
permutation symmetry in recovery. It does not establish a quantum speedup
or a generally small iteration count: the refined experiment involves
millions of updates in total, and one quantum update can entail costly
state preparation and expectation estimation. The present evidence
concerns ideal Gibbs states and exact expectation access in the
mathematical algorithm, evaluated numerically in double precision.
Circuit synthesis, shot noise, device noise, and resource estimates
remain separate questions for subsequent work.

\section{A portfolio-selection example through a QUBO relaxation}
\label{sec:portfolio}

The option-bound problem is the primary application of this paper. A small
portfolio example illustrates a second route from a financial model to HU:
the semidefinite relaxation of a quadratic unconstrained binary optimization
(QUBO) problem studied by Brand\~ao et al.~\cite{brandao2022}. This example
uses a cardinality-constrained, equally weighted variant of the
mean--variance model~\cite{markowitz1952},  rather than a continuous portfolio
allocation problem. As this is a very well-known   example \cite{markowitz1952, lindo2013},
 we keep the presentation brief.

\subsection{Data, budget, and binary objective}

Let $\mu$ be the sample mean of net returns and $\Sigma$ their sample
covariance. We choose $B=2$ assets from $n=4$,
assign weights $w=x/B$, and set $\gamma=0.1$. The problem is
\begin{equation}
 \min_{x\in\{0,1\}^n,\;\boldsymbol 1^{\mathsf T}x=B}
 f(x):=\frac{\gamma}{2B^2}x^{\mathsf T}\Sigma x
       -\frac{1}{B}\mu^{\mathsf T}x
       =x^{\mathsf T}Fx,
 \qquad
 F=\frac{\gamma\Sigma}{2B^2}-\operatorname{Diag}(\mu/B).
 \label{eq:portfolio-objective}
\end{equation}

Define $L=\sum_{ij}|F_{ij}|$ and $p=1+L$. The penalized objective is
\begin{equation}
 f_p(x)=f(x)+p(\boldsymbol 1^{\mathsf T}x-B)^2
       =x^{\mathsf T}Qx+pB^2,
 \qquad Q=F+p\boldsymbol 1\boldsymbol 1^{\mathsf T}-2BpI_n.
 \label{eq:portfolio-qubo}
\end{equation}
For any two binary vectors $x,y$, $|f(x)-f(y)|\leq L$. Every infeasible
binary vector incurs a penalty of at least $p>L$, so every minimizer
of~\eqref{eq:portfolio-qubo} satisfies the budget. 

\subsection{Spin lifting, HU, and financial recovery}

Introduce $d=n+1$ spins and place the reference spin last:
$x_i=(1+s_i s_d)/2$, with $s\in\{-1,1\}^d$. Direct expansion gives
\begin{equation}
 f_p(x)=s^{\mathsf T}Cs,\qquad
 C=\begin{pmatrix}
 Q/4 & Q\boldsymbol 1/4\\
 \boldsymbol 1^{\mathsf T}Q/4 &
 \boldsymbol 1^{\mathsf T}Q\boldsymbol 1/4+pB^2
 \end{pmatrix}.
 \label{eq:portfolio-spin}
\end{equation}
Replacing $ss^{\mathsf T}$ by a positive semidefinite matrix yields
\begin{equation}
 v_{\mathrm{SDP}}=
 \min\{\tr(CZ):Z\succeq0,\ \operatorname{diag}Z=\boldsymbol 1\}.
 \label{eq:portfolio-sdp}
\end{equation}
The diagonal contribution to the objective is constant on this feasible
set. Put $C_0=C-\operatorname{Diag}(\operatorname{diag}C)$,
$a=\|C_0\|_{\mathrm{op}}$, $c_0=\tr C$, and $A=-C_0/a$. With
$\rho=Z/d$, minimizing~\eqref{eq:portfolio-sdp} is equivalent to maximizing
$\tr(A\rho)$ over density matrices with uniform diagonal, and
\begin{equation}
 \tr(CZ)=c_0-da\,\tr(A\rho),\qquad \|A\|_{\mathrm{op}}=1.
 \label{eq:portfolio-density}
\end{equation}

For a trial target $\lambda\in[-1,1]$, the HU call starts from $H=0$ and
accepts when
\begin{equation}
 \lambda-\tr(A\rho)\leq\epsilon_H,
 \qquad
 \|\operatorname{diag}\rho-\boldsymbol 1/d\|_1\leq\epsilon_H.
 \label{eq:portfolio-acceptance}
\end{equation}
If the objective test fails, the separating observable is $P=-A$, with
right-hand side $b=-\lambda$. Otherwise, for
$q=\operatorname{sign}(\operatorname{diag}\rho-\boldsymbol 1/d)$, use
$P=\operatorname{Diag}(q)$ and $b=\boldsymbol 1^{\mathsf T}q/d$.
The latter separates the uniform-diagonal set because
$\tr(P\rho)-b=\|\operatorname{diag}\rho-\boldsymbol 1/d\|_1$.
Both observables have operator norm at most one. The update is
$H\leftarrow H+(\epsilon_H/16)P$, followed by the Gibbs-state formula
\eqref{eq:gibbs-state}. This smaller step follows the QUBO HU convention
used here; the same potential-decrease argument applies.

We also accumulate $u\leftarrow u+(\epsilon_H/16)b$. A positive minimum
eigenvalue of $H-uI_d$ detects exact infeasibility in exact arithmetic.
The code uses a floating-point guard, gives approximate acceptance priority,
and reports \texttt{unknown} if neither test resolves a call before its cap.
Threshold bisection raises its lower endpoint on acceptance, lowers its
upper endpoint on a numerical infeasibility witness, and stops on
\texttt{unknown}. Its final width is an algorithmic resolution, not an
optimality certificate.

For each accepted state, a diagonal congruence recovers a feasible SDP matrix:
\begin{equation}
 \widehat Z=D^{-1/2}\rho D^{-1/2},\qquad
 D=\operatorname{Diag}(\operatorname{diag}\rho).
 \label{eq:portfolio-repair}
\end{equation}
When $D$ is positive, this preserves positive semidefiniteness and gives
$\operatorname{diag}\widehat Z=\boldsymbol 1$. We retain the smallest
recovered objective over the accepted calls. Gaussian hyperplane rounding
then draws $g\sim\mathcal N(0,I_d)$,
where $\mathcal N(0,I_d)$ denotes the $d$-dimensional Gaussian distribution 
with zero mean and identity covariance; equivalently, the components of $g$  are independent standard normal random variables.
Then it sets $v=\widehat Z^{1/2}g$, and uses
$x_i=(1+\operatorname{sign}(v_i)\operatorname{sign}(v_d))/2$.
We evaluate feasible raw samples and, separately, a budget projection that
selects the $B$ largest scores $v_i\operatorname{sign}(v_d)$. The latter is
an explicit classical heuristic. 

\subsection{Numerical illustration}

For the numerical example, we use  the four-asset data provided
by LINDO Systems~\cite[Sect.~4.2.1, page 104]{lindo2013}, which is included
 in the accompanying  MATLAB code \texttt{portfolio\_qubo.m}.

We use $\epsilon_H=0.01$, a cap of $120{,}000$ updates per call, at most
18 bisections, target width $10^{-4}$, and 5,000 rounding trials with seed
20261116. Fifteen calls resolve the threshold search, using 117,123 updates
in total; the best recovered SDP matrix comes from call 14. Its minimum
eigenvalue is $6.34\times10^{-5}$ and its diagonal is one to working
precision. Table~\ref{tab:portfolio} separates the continuous relaxation
from the financially feasible binary portfolios.

\begin{table}[t]
\centering
\caption{Four-asset portfolio illustration. The binary objective is
\eqref{eq:portfolio-objective}; the SDP uses the full penalized objective,
including its constant. Lower is better.}
\label{tab:portfolio}
\begin{tabular}{lr}
\toprule
Method & Objective\\
\midrule
MOSEK SDP reference & $-0.2221581269$\\
HU with diagonal congruence & $-0.1847596753$\\
Budget-feasible optimum by enumeration & $-0.2208316088$\\
MOSEK budget-constrained binary QP & $-0.2208316088$\\
Best feasible raw HU rounding & $-0.2208316088$\\
Best budget-projected HU rounding & $-0.2208316088$\\
\bottomrule
\end{tabular}
\end{table}

Enumeration and MOSEK agree on the unique binary optimum
$x=(0,0,1,1)^{\mathsf T}$, assigning one half of the capital to each  selected asset.
 The sample expected net return is $0.224125$, the variance is
$0.0658678239$, and the mean--variance objective is $-0.2208316088$.
Both rounding variants recover this portfolio; 3,262 of the 5,000 raw
samples satisfy the budget. The SDP relaxation gap is approximately
$0.00132652$, whereas the recovered HU SDP objective remains $0.03739845$
above the MOSEK SDP value. Thus this example demonstrates a correct
financial-to-HU formulation and successful binary recovery on a small
instance.

\section{Conclusions and outlook}\label{sec:conclusions}
The principal contribution of this work is an explicit connection between a financial semidefinite bound and density-matrix feasibility. For a European call on the best performance among equally funded positions, the Boyle--Lin problem provides an upper valuation bound from first and second moments. Congruence whitening, positive-semidefinite slack blocks, and a threshold-dependent trace normalization turn this problem into unit-width constraints suitable for Hamiltonian Updates. These transformations have direct counterparts in the accompanying MATLAB implementation of the three-asset benchmark.

Financial recovery is an essential part of this construction. An approximately feasible density matrix does not automatically define a feasible quadratic majorant of the option payoff. The conservative repair provides a general construction, whereas permutation symmetry permits a more selective correction. A central structural result is that this symmetric recovery extends to every number of assets $n\geq2$: its input still consists of four linear functionals, and its classical optimization still consists of a $2\times2$ positive-part correction and a single positive scalar. The asset count changes explicit coefficients, including the transverse Schur term $(n-1)/(4n\alpha)$, rather than the number of readout quantities. Section~\ref{sec:general-symmetric-recovery} provides the construction and its justification; the three-asset formulas used in the experiments are its special case. This gives a concrete financial readout target for larger symmetric instances without assuming full density-matrix tomography. 

Singular moment data also admit a mathematically controlled treatment. Reduction to $\operatorname{Ran}(G_K)$ makes whitening possible on the positive spectrum, preserves the optimal value as an infimum, and permits a globally feasible completion with arbitrarily small additional objective cost. This statement distinguishes a majorant on the moment-implied support from a global majorant and does not assume attainment at a boundary threshold. The state-register size is $\lceil\log_2((n+1)^2+1)\rceil$ in the full-rank lifting and $\lceil\log_2((n+1)k+1)\rceil$ after rank-$k$ reduction. These counts concern state representation; preparation and ancillary resources remain separate. The singular and arbitrary-asset extensions are theoretical results, while the reported simulations use the positive-definite three-asset benchmark.

The five-strike benchmark demonstrates the importance of the recovery step. Under the final $\epsilon_H=0.01$ configuration, every symmetric recovered value differs from the numerical MOSEK reference for the same SDP by less than 0.01 dollar. Conservative recoveries remain substantially higher. These results establish the accuracy of the combined formulation, ideal HU trajectory, and recovery on the tested moment data. They do not identify the market price of the contract, establish an exact optimality gap, or constitute an empirical calibration of homogeneous risks. Contractual normalization fixes equal initial exposure, while risk homogeneity remains a separate modeling assumption. Appendix~\ref{app:contract} develops the contract terms, the economic interpretation of this assumption, and the relation between instantaneous risks and terminal moments.

The portfolio example connects the same density-matrix viewpoint to the established HU relaxation of quadratic binary optimization. It also distinguishes two questions that are easily conflated: approximation of a continuous SDP bound and recovery of a feasible discrete financial decision. Budget enforcement, the auxiliary spin, and the rounding rule must be carried through consistently. Such a small example is useful for checking the complete mathematical chain and for reproducibility; it is not a computational scaling experiment.

Several questions remain open. Finite sampling must be propagated through the separation oracle, the stopping decisions, and the financial recovery. A complete quantum resource analysis must include data access, Gibbs-state preparation, expectation estimation, and classical postprocessing. Noise-free quantum hardware would still incur these costs. Moreover, permutation symmetry also benefits classical optimization, so any future claim of computational advantage must use classical baselines that exploit the same structure. Resource studies of quantum interior-point methods and HU underline this distinction between favorable asymptotic behavior and practical execution costs~\cite{dalzell2023,henze2025}.

The present results provide a reproducible starting point for that next stage: a mathematically explicit financial input, a normalized HU problem, a measurable recovery target, and monetary accuracy assessed against a classical SDP reference. Our quantum version of the Boyle-Lin problem and our numerical experiments suggest it is a strong candidate for quantum implementation, given that it features highly sparse matrices, the required number of qubits scales logarithmically with the number of assets, and high precision is achieved even with a relatively large \(\epsilon _{H}\). Future work can then quantify the effects of shot noise, approximate state preparation, circuit constructions, and hardware imperfections on these same financial outputs.
\section*{}

\medskip\noindent\textbf{Acknowledgments}  The authors acknowledge G. Coutinho (DCC-UFMG) for fruitful discussions.

\medskip\noindent\textbf{Author Contributions}
R.O.V  proposed the problem, developed the mathematical formulation, implemented the codes, and wrote the paper. D.L.B.F revised both the mathematical formulation and the
manuscript.

\medskip\noindent\textbf{Funding}
The authors acknowledge partial funding from Banco Inter/DCC-UFMG through the project “Paradigmas Quânticos e Potenciais Aplicações ao Mercado Financeiro”. Coverage of the article processing charge will be requested under the CAPES–Springer Nature open access agreement, subject to eligibility and approval.

\medskip\noindent\textbf{Open access} This preprint is distributed under the Creative Commons Attribution 4.0 International licence (CC BY 4.0).

\medskip\noindent\textbf{Data and code availability}
The accompanying reproducibility package includes two  MATLAB codes:  \texttt{boyle\_lin.m} and \texttt{portfolio\_qubo.m}, and instructions for reconstructing the reported outputs, at the public repository   \url{https://github.com/reinaldoovianna-ops/HU\_QFinance}.

\appendix
\section{A symmetric European best-of call: contract design and economic interpretation}
\label{app:contract}

This appendix develops the contract and economic interpretation summarized in
Section~\ref{subsec:contract-motivation}. Equal initial position values are
imposed by contractual normalization. Homogeneous risk parameters are a
separate modeling assumption for selected, economically comparable
underlyings. The derivation below makes that distinction explicit and connects
the terminal moments to the financial bound studied in the main text.

\subsection{The contract and its economic purpose}
Consider $n\geq2$ stocks denominated in the same currency, with observed inception prices $S_i(0)>0$. Choose a common reference investment $A>0$ and define fixed contractual positions
\begin{equation}
 w_i=\frac{A}{S_i(0)},\qquad X_i(t)=w_iS_i(t),\qquad X_i(0)=A.
 \label{eq:app-contract-positions}
\end{equation}
Thus each $X_i$ is the value of an equally funded position. The weights are set when the contract is agreed and remain fixed until maturity; fractional exposures are permitted in this idealized specification. No rounding of market prices is required. The reference amount $A$ sets the payoff scale; it is not the option premium or a requirement that the option holder purchase all $n$ positions.

For a strike $K>0$ and maturity $T>0$, the cash-settled European payoff is
\begin{align}
 \Psi_K(X(T))
 &=\left(\max_{1\leq i\leq n}X_i(T)-K\right)_+ \nonumber\\
 &=A\left(\max_{1\leq i\leq n}\frac{S_i(T)}{S_i(0)}-\frac{K}{A}\right)_+,
 \qquad (u)_+:=\max\{u,0\}.
 \label{eq:app-contract-payoff}
\end{align}
Writing $R_i(T)=S_i(T)/S_i(0)-1$ and $h_K=K/A-1$ gives the equivalent expression
\begin{equation}
 \Psi_K(X(T))=A\bigl(\max_i R_i(T)-h_K\bigr)_+.
 \label{eq:app-contract-return-payoff}
\end{equation}
The holder receives exposure to the strongest performance above a common return threshold, without choosing the eventual outperformer at inception. When $K=A$, the payoff equals $A$ times the largest positive return. When $K=1.10A$, a positive payment requires at least one underlying to appreciate by more than $10\%$. Exercise and settlement occur only at maturity, with a single terminal observation.

This payoff has a documented contractual analogue. Goldman Sachs' equity index-linked note documentation defines a supplemental payment using the largest percentage appreciation among specified indices \cite[pp.~S-3--S-7]{goldman2008}. With unit participation, no additional cap or positive minimum, and a single terminal observation, that component has the form of \eqref{eq:app-contract-return-payoff} with $h_K=0$. Our contract isolates the option component and allows a general threshold $h_K$; the principal repayment and issuer credit exposure of a complete structured note are outside this specification. The citation establishes the relevance of normalized best-performance payoffs, rather than an empirical calibration for the assets considered here.

The normalization in \eqref{eq:app-contract-positions} is part of the proposed contract. For unequal original prices, it changes a call on the maximum raw share price into a call on the maximum normalized investment value. Its economic meaning is therefore fixed explicitly at inception.

\subsection{Why a homogeneous risk model is plausible}
The underlying universe should be selected for comparable economic exposures: for example, a group within the same market or sector, with similar volatility, sensitivity to shared conditions, and dividend characteristics. These criteria concern percentage returns and sources of risk. Equal initial investment alone places no restriction on volatility or dependence.

For such a group, a common-factor model offers a parsimonious baseline. Shared shocks capture market or sector conditions, while asset-specific shocks permit different realized performances. Homogeneity means comparable ex ante risk profiles; it leaves room for uncertainty about which asset will outperform. For clarity, we assume non-dividend-paying assets, constant coefficients, and a constant risk-free rate $r$, as in the numerical benchmark. Under a risk-neutral pricing measure $\mathbb Q$, let
\begin{equation}
 \frac{dX_i(t)}{X_i(t)}
 =r\,dt+\sigma_{\mathrm c}\,dB_0(t)
       +\sigma_{\mathrm{id}}\,dB_i(t),\qquad i=1,\ldots,n,
 \label{eq:app-contract-factor}
\end{equation}
where $B_0,B_1,\ldots,B_n$ are independent standard Brownian motions, $\sigma_{\mathrm c}\geq0$, and $\sigma_{\mathrm{id}}>0$. The common loading $\sigma_{\mathrm c}$ measures exposure to shared shocks, and $\sigma_{\mathrm{id}}$ measures residual asset-specific uncertainty. Consequently,
\begin{equation}
 \sigma^2=\sigma_{\mathrm c}^2+\sigma_{\mathrm{id}}^2,
 \qquad
 \varrho=\frac{\sigma_{\mathrm c}^2}{\sigma^2}\in[0,1),
 \label{eq:app-contract-vol-corr}
\end{equation}
where $\sigma$ is the common instantaneous return volatility and $\varrho$ is the common pairwise instantaneous return correlation.

Equivalently, $W_i=(\sigma_{\mathrm c}B_0+\sigma_{\mathrm{id}}B_i)/\sigma$ are correlated standard Brownian motions, with $d\langle W_i,W_j\rangle_t=\varrho\,dt$ for $i\ne j$. The terminal positions satisfy
\begin{equation}
 X_i(T)=A\exp\!\left[
   \left(r-\frac{\sigma^2}{2}\right)T
   +\sigma_{\mathrm c}B_0(T)+\sigma_{\mathrm{id}}B_i(T)\right].
 \label{eq:app-contract-terminal}
\end{equation}
In this notation $W_i$ is a stochastic process, while $\varrho$ is the correlation coefficient. Strong common exposure can explain a large positive correlation. Equal total volatility also requires comparable residual risk, which is an additional modeling assumption.

There is a related statistical rationale for pooling parameters when estimated differences are small relative to estimation uncertainty. Ledoit and Wolf \cite{ledoitwolf2004} use a constant-correlation target for covariance shrinkage. Their target retains unequal individual variances, so it does not imply the common-volatility restriction used here. Their portfolio-estimation results motivate structured dependence models, but do not validate this contract's pricing-measure parameters.

The symmetric specification should therefore be assessed against volatility and dependence information for the selected underlyings and maturity. Historical estimates can inform that assessment, but are not automatically risk-neutral moments. A common constant dividend yield $q$ can be accommodated by replacing $r$ with $r-q$ in the price dynamics, while retaining discounting at $r$. Heterogeneous yields, volatility, factor exposure, or currency risk require corresponding changes to the model.

\subsection{Terminal moments and permutation symmetry}
Let $\mu=\E_{\mathbb Q}[X(T)]$ and $\Sigma=\operatorname{Cov}_{\mathbb Q}(X(T))$, and let $\one=\one_n$ denote the all-ones vector and $I_n$ the identity matrix. Write $m$ for the common terminal mean, $v$ for each marginal variance, and $c$ for the covariance between two distinct positions. The Gaussian exponential moments of \eqref{eq:app-contract-terminal} give
\begin{equation}
 \begin{aligned}
 m&=Ae^{rT},\\
 v&=A^2e^{2rT}\bigl(e^{\sigma^2T}-1\bigr),\\
 c&=A^2e^{2rT}\bigl(e^{\varrho\sigma^2T}-1\bigr).
 \end{aligned}
 \label{eq:app-contract-scalar-moments}
\end{equation}
\begin{equation}
 \mu=m\one,\qquad
 \Sigma=(v-c)I_n+c\one\one^{\mathsf T}.
 \label{eq:app-contract-moments}
\end{equation}
Here $v$ is a terminal position variance and $c$ is a covariance between distinct positions. The terminal level correlation is $c/v$, which generally differs from the instantaneous correlation $\varrho$. Moreover, $v>c\geq0$ under the stated assumptions, so $\Sigma$ is positive definite.

For the dimensionless vector $z=X(T)/K$ and its augmentation $\xi(z)=(z^{\mathsf T},1)^{\mathsf T}$, the moment matrix entering the valuation problem is
\begin{equation}
 G_K=\E_{\mathbb Q}\bigl[\xi(z)\xi(z)^{\mathsf T}\bigr]
 =\begin{bmatrix}
 \dfrac{(v-c)I_n+(c+m^2)\one\one^{\mathsf T}}{K^2}
   & \dfrac{m}{K}\one\\[6pt]
 \dfrac{m}{K}\one^{\mathsf T} & 1
 \end{bmatrix}.
 \label{eq:app-contract-G}
\end{equation}
For any asset permutation matrix $P$, define $\Pi=\diag(P,1)$. Then
\begin{equation}
 \Pi G_K\Pi^{\mathsf T}=G_K.
 \label{eq:app-contract-invariance}
\end{equation}
The relevant symmetry is invariance under asset relabeling. It is stronger than the transpose symmetry possessed by every covariance or moment matrix. It follows jointly from equal initial positions, common drift, common volatility, and common pairwise dependence. Only the moment symmetry in \eqref{eq:app-contract-G} is needed for the corresponding SDP reductions; a fully specified lognormal distribution is unnecessary once the moments are supplied.

The historical Boyle--Lin example \cite{boyle1997} is consistent with this interpretation. For three underlying positions, its model parameters are $A=40$, $r=0.10$, $T=1$, $\sigma=0.30$, and $\varrho=0.90$. Equation~\eqref{eq:app-contract-scalar-moments} gives approximately $m=44.20684$, $v=184.03957$, and $c=164.88135$. The rounded numerical instance uses
\begin{equation}
 \mu=44.21\one_3,\qquad
 \Sigma=19.16I_3+164.88\one_3\one_3^{\mathsf T}.
 \label{eq:app-contract-benchmark}
\end{equation}
These rounded inputs preserve permutation symmetry and define the benchmark actually being solved. They should be distinguished from the unrounded model moments and from a calibration to an identified set of traded assets. The five strikes $K\in\{30,35,40,45,50\}$ correspond to return thresholds $h_K\in\{-0.25,-0.125,0,0.125,0.25\}$ for $A=40$; each strike defines a separate contract.

\subsection{What Boyle--Lin and Hamiltonian updates compute}
For specified pricing-measure moments, the Boyle--Lin approach \cite{boyle1997} bounds the discounted expected payoff using quadratic majorants. To state the connection explicitly, let $d=n+1$, let $e_j$ be the standard basis vectors of $\R^d$, let $\mathbb S^d$ denote the real symmetric $d\times d$ matrices, and define
\begin{equation}
 D_i=e_de_d^{\mathsf T}
       -\frac12\bigl(e_ie_d^{\mathsf T}+e_de_i^{\mathsf T}\bigr).
 \label{eq:app-contract-D}
\end{equation}
A symmetric matrix $Q$ satisfying $Q\succeq0$ and $Q+D_i\succeq0$ for every $i$ provides a global quadratic majorant:
\begin{equation}
 \xi(z)^{\mathsf T}Q\xi(z)\geq\max\{0,z_1-1,\ldots,z_n-1\}.
 \label{eq:app-contract-majorant}
\end{equation}
Indeed, $\xi(z)^{\mathsf T}D_i\xi(z)=1-z_i$. The associated dimensionless SDP is
\begin{equation}
 p_K^\star=\min_{Q\in\mathbb S^d}\ \langle G_K,Q\rangle
 \quad\text{subject to}\quad
 Q\succeq0,\quad Q+D_i\succeq0\quad(i=1,\ldots,n),
 \label{eq:app-contract-sdp}
\end{equation}
where $\langle G_K,Q\rangle=\tr(G_KQ)$. For every feasible recovered matrix $\widehat Q$,
\begin{equation}
 \underbrace{e^{-rT}\E_{\mathbb Q}[\Psi_K(X(T))]}_{V_0^{\mathbb Q}}
 \ \leq\ K e^{-rT}p_K^\star
 \ \leq\ K e^{-rT}\langle G_K,\widehat Q\rangle.
 \label{eq:app-contract-bound}
\end{equation}
These inequalities hold for any terminal distribution having the specified moments. The homogeneous model above has $G_K\succ0$, so the minimum in~\eqref{eq:app-contract-sdp} is attained. More generally, for singular moment data one replaces this minimum by an infimum; the support reduction and global completion in Section~\ref{sec:singular-moments} preserve the financial interpretation of the bound. Because the majorant is imposed globally on $\R^n$, the SDP value need not be the sharpest possible bound when further support restrictions are available.

Under \eqref{eq:app-contract-invariance}, permuting any feasible $Q$ preserves feasibility and objective value. Averaging over all asset permutations therefore gives a permutation-invariant feasible matrix with the same objective. This explains why exploiting symmetry is mathematically appropriate for this model, including in financial recovery from an approximate HU state.

The Hamiltonian Updates (HU) formulation in Sections~\ref{sec:hu}--\ref{sec:formulation} builds on the quantum SDP framework of Brand\~ao et al.\ \cite{brandao2019} and the HU method of Brand\~ao, Kueng, and Stilck Fran\c{c}a~\cite{brandao2022}. It approximates the transformed problem. Financial recovery must produce a matrix satisfying the original majorant constraints before the final inequality in \eqref{eq:app-contract-bound} can be invoked. The conservative recovery applies generally, while the specialized recovery exploits the permutation structure. In floating-point simulations, their feasibility and monetary values are assessed numerically; they are not exact-arithmetic certificates.

The intended valuation at inception is thus an upper bound on a pricing-measure expected payoff. It is not a forecast of the underlying prices at maturity or, by itself, a unique market quotation. Agreement with a MOSEK solution assesses the numerical accuracy of the HU solution to the same SDP. Empirical pricing accuracy also depends on the input moments and the tightness of the bound. Likewise, ideal MATLAB simulations test the behavior of the reformulated algorithm; they do not alone establish a quantum runtime advantage.

The symmetric contract provides an economically interpretable setting for this numerical study: equal initial exposures are built into its terms, homogeneous risks are an explicit approximation for a selected underlying universe, and the valuation bound can support quotation analysis or comparison with fully specified pricing models. Sensitivity to heterogeneous moments is the natural next test of the financial consequences of the symmetry assumption.

\bibliography{references}

@article{boyle1997,
  author = {Boyle, Phelim P. and Lin, X. Sheldon},
  title = {Bounds on contingent claims based on several assets},
  journal = {Journal of Financial Economics},
  volume = {46}, number = {3}, pages = {383--400}, year = {1997},
  doi = {10.1016/S0304-405X(97)00035-4}
}

@article{bertsimas2002,
  author = {Bertsimas, Dimitris and Popescu, Ioana},
  title = {On the relation between option and stock prices: A convex optimization approach},
  journal = {Operations Research},
  volume = {50}, number = {2}, pages = {358--374}, year = {2002},
  doi = {10.1287/opre.50.2.358.424}
}

@article{henrion2023,
  author = {Henrion, Didier and Kirschner, Felix and de Klerk, Etienne and Korda, Milan and Lasserre, Jean-Bernard and Magron, Victor},
  title = {Revisiting semidefinite programming approaches to options pricing: Complexity and computational perspectives},
  journal = {INFORMS Journal on Computing},
  volume = {35}, number = {2}, pages = {335--349}, year = {2023},
  doi = {10.1287/ijoc.2022.1220},
  eprint = {2111.07701}, archivePrefix = {arXiv}
}

@misc{goldman2008,
  author = {{The Goldman Sachs Group, Inc.}},
  title = {Medium-Term Notes, Series D: Equity Index-Linked Notes Linked to an Index or a Basket of Indices},
  year = {2008},
  howpublished = {Prospectus Supplement No.~32, October 10, 2008},
  note = {SEC EDGAR, Rule 424(b)(2), registration no.~333-154173, pp.~S-3--S-7. Accessed 16 November 2026},
  url = {https://www.sec.gov/Archives/edgar/data/886982/000119312508209249/d424b2.htm}
}

@article{ledoitwolf2004,
  author = {Ledoit, Olivier and Wolf, Michael},
  title = {Honey, I shrunk the sample covariance matrix},
  journal = {The Journal of Portfolio Management},
  volume = {30}, number = {4}, pages = {110--119}, year = {2004},
  doi = {10.3905/jpm.2004.110}
}

@article{markowitz1952,
  author = {Markowitz, Harry},
  title = {Portfolio selection},
  journal = {The Journal of Finance},
  volume = {7}, number = {1}, pages = {77--91}, year = {1952},
  doi = {10.1111/j.1540-6261.1952.tb01525.x}
}

@book{markowitz1959,
  author = {Markowitz, Harry M.},
  title = {Portfolio Selection: Efficient Diversification of Investments},
  publisher = {John Wiley \& Sons},
  address = {New York},
  series = {Cowles Foundation Monographs}, number = {16}, year = {1959},
  url = {https://cowles.yale.edu/research/cfm-16-portfolio-selection-efficient-diversification-investments}
}

@manual{lindo2013,
  author = {{LINDO Systems}},
  title = {Optimization Modeling in Spreadsheets with {What'sBest!}},
  organization = {LINDO Systems}, year = {2013}, month = jun,
  note = {Preliminary version; Section 4.2.1, p. 104},
  url = {https://www.lindo.com/library/SpreadSheetOptimization.pdf}
}

@article{herman2023,
  author = {Herman, Dylan and Googin, Cody and Liu, Xiaoyuan and Sun, Yue and Galda, Alexey and Safro, Ilya and Pistoia, Marco and Alexeev, Yuri},
  title = {Quantum computing for finance},
  journal = {Nature Reviews Physics},
  volume = {5}, pages = {450--465}, year = {2023},
  doi = {10.1038/s42254-023-00603-1},
  eprint = {2307.11230}, archivePrefix = {arXiv}
}

@article{rebentrost2018pricing,
  author = {Rebentrost, Patrick and Gupt, Brajesh and Bromley, Thomas R.},
  title = {Quantum computational finance: {Monte Carlo} pricing of financial derivatives},
  journal = {Physical Review A},
  volume = {98}, pages = {022321}, year = {2018},
  doi = {10.1103/PhysRevA.98.022321},
  eprint = {1805.00109}, archivePrefix = {arXiv}
}

@article{stamatopoulos2020,
  author = {Stamatopoulos, Nikitas and Egger, Daniel J. and Sun, Yue and Zoufal, Christa and Iten, Raban and Shen, Ning and Woerner, Stefan},
  title = {Option pricing using quantum computers},
  journal = {Quantum}, volume = {4}, pages = {291}, year = {2020},
  doi = {10.22331/q-2020-07-06-291},
  eprint = {1905.02666}, archivePrefix = {arXiv}
}

@article{woerner2019,
  author = {Woerner, Stefan and Egger, Daniel J.},
  title = {Quantum risk analysis},
  journal = {npj Quantum Information}, volume = {5}, pages = {15}, year = {2019},
  doi = {10.1038/s41534-019-0130-6},
  eprint = {1806.06893}, archivePrefix = {arXiv}
}

@article{egger2021credit,
  author = {Egger, Daniel J. and Garc{\'i}a Guti{\'e}rrez, Ricardo and Cahu{\'e} Mestre, Jordi and Woerner, Stefan},
  title = {Credit risk analysis using quantum computers},
  journal = {IEEE Transactions on Computers},
  volume = {70}, number = {12}, pages = {2136--2145}, year = {2021},
  doi = {10.1109/TC.2020.3038063},
  eprint = {1907.03044}, archivePrefix = {arXiv}
}

@article{alcazar2022,
  author = {Alcazar, Javier and Cadarso, Andrea and Katabarwa, Amara and Mauri, Marta and Peropadre, Borja and Wang, Guoming and Cao, Yudong},
  title = {Quantum algorithm for credit valuation adjustments},
  journal = {New Journal of Physics},
  volume = {24}, pages = {023036}, year = {2022},
  doi = {10.1088/1367-2630/ac5003},
  eprint = {2105.12087}, archivePrefix = {arXiv}
}

@article{han2026,
  author = {Han, Jeong Yu and Cheng, Bin and Vu, Dinh-Long and Rebentrost, Patrick},
  title = {Quantum advantage for multi-option portfolio pricing and valuation adjustments},
  journal = {Quantitative Finance},
  volume = {26}, number = {3}, pages = {467--489}, year = {2026},
  doi = {10.1080/14697688.2026.2614573},
  eprint = {2203.04924}, archivePrefix = {arXiv}
}

@article{miyamoto2022,
  author = {Miyamoto, Koichi},
  title = {Bermudan option pricing by quantum amplitude estimation and {Chebyshev} interpolation},
  journal = {EPJ Quantum Technology},
  volume = {9}, pages = {3}, year = {2022},
  doi = {10.1140/epjqt/s40507-022-00124-3},
  eprint = {2108.09014}, archivePrefix = {arXiv}
}

@inproceedings{doriguello2022,
  author = {Doriguello, Jo{\~a}o F. and Luongo, Alessandro and Bao, Jinge and Rebentrost, Patrick and Santha, Miklos},
  title = {Quantum algorithm for stochastic optimal stopping problems with applications in finance},
  booktitle = {17th Conference on the Theory of Quantum Computation, Communication and Cryptography (TQC 2022)},
  series = {Leibniz International Proceedings in Informatics},
  volume = {232}, pages = {1--24}, year = {2022}, note = {Article 2},
  publisher = {Schloss Dagstuhl--Leibniz-Zentrum f{\"u}r Informatik},
  address = {Dagstuhl, Germany},
  doi = {10.4230/LIPIcs.TQC.2022.2}
}

@article{fontanela2021,
  author = {Fontanela, Filipe and Jacquier, Antoine and Oumgari, Mugad},
  title = {Short communication: A quantum algorithm for linear {PDEs} arising in finance},
  journal = {SIAM Journal on Financial Mathematics},
  volume = {12}, number = {4}, pages = {SC98--SC114}, year = {2021},
  doi = {10.1137/21M1397878},
  eprint = {1912.02753}, archivePrefix = {arXiv}
}

@article{zoufal2019,
  author = {Zoufal, Christa and Lucchi, Aur{\'e}lien and Woerner, Stefan},
  title = {Quantum generative adversarial networks for learning and loading random distributions},
  journal = {npj Quantum Information},
  volume = {5}, pages = {103}, year = {2019},
  doi = {10.1038/s41534-019-0223-2},
  eprint = {1904.00043}, archivePrefix = {arXiv}
}

@article{stamatopoulos2022,
  author = {Stamatopoulos, Nikitas and Mazzola, Guglielmo and Woerner, Stefan and Zeng, William J.},
  title = {Towards quantum advantage in financial market risk using quantum gradient algorithms},
  journal = {Quantum}, volume = {6}, pages = {770}, year = {2022},
  doi = {10.22331/q-2022-07-20-770},
  eprint = {2111.12509}, archivePrefix = {arXiv}
}

@article{matsakos2024,
  author = {Matsakos, Titos and Nield, Stuart},
  title = {Quantum {Monte Carlo} simulations for financial risk analytics: Scenario generation for equity, rate, and credit risk factors},
  journal = {Quantum}, volume = {8}, pages = {1306}, year = {2024},
  doi = {10.22331/q-2024-04-04-1306},
  eprint = {2303.09682}, archivePrefix = {arXiv}
}

@article{rebentrost2024portfolio,
  author = {Rebentrost, Patrick and Lloyd, Seth},
  title = {Quantum computational finance: Quantum algorithm for portfolio optimization},
  journal = {KI -- K{\"u}nstliche Intelligenz},
  volume = {38}, pages = {327--338}, year = {2024},
  doi = {10.1007/s13218-024-00870-9},
  eprint = {1811.03975}, archivePrefix = {arXiv}
}

@inproceedings{kerenidis2019,
  author = {Kerenidis, Iordanis and Prakash, Anupam and Szil{\'a}gyi, D{\'a}niel},
  title = {Quantum algorithms for portfolio optimization},
  booktitle = {Proceedings of the 1st ACM Conference on Advances in Financial Technologies},
  publisher = {Association for Computing Machinery},
  address = {New York, NY, USA},
  year = {2019},
  doi = {10.1145/3318041.3355465},
  eprint = {1908.08040}, archivePrefix = {arXiv}
}

@article{dalzell2023,
  author = {Dalzell, Alexander M. and Clader, B. David and Salton, Grant and Berta, Mario and Lin, Cedric Yen-Yu and Bader, David A. and Stamatopoulos, Nikitas and Schuetz, Martin J. A. and Brand{\~a}o, Fernando G. S. L. and Katzgraber, Helmut G. and Zeng, William J.},
  title = {End-to-end resource analysis for quantum interior-point methods and portfolio optimization},
  journal = {PRX Quantum}, volume = {4}, pages = {040325}, year = {2023},
  doi = {10.1103/PRXQuantum.4.040325},
  eprint = {2211.12489}, archivePrefix = {arXiv}
}

@article{augustino2023,
  author = {Augustino, Brandon and Nannicini, Giacomo and Terlaky, Tam{\'a}s and Zuluaga, Luis F.},
  title = {Quantum interior point methods for semidefinite optimization},
  journal = {Quantum}, volume = {7}, pages = {1110}, year = {2023},
  doi = {10.22331/q-2023-09-11-1110},
  eprint = {2112.06025}, archivePrefix = {arXiv}
}

@article{rosenberg2016,
  author = {Rosenberg, Gili and Haghnegahdar, Poya and Goddard, Phil and Carr, Peter and Wu, Kesheng and L{\'o}pez de Prado, Marcos},
  title = {Solving the optimal trading trajectory problem using a quantum annealer},
  journal = {IEEE Journal of Selected Topics in Signal Processing},
  volume = {10}, number = {6}, pages = {1053--1060}, year = {2016},
  doi = {10.1109/JSTSP.2016.2574703},
  eprint = {1508.06182}, archivePrefix = {arXiv}
}

@article{venturelli2019,
  author = {Venturelli, Davide and Kondratyev, Alexei},
  title = {Reverse quantum annealing approach to portfolio optimization problems},
  journal = {Quantum Machine Intelligence},
  volume = {1}, pages = {17--30}, year = {2019},
  doi = {10.1007/s42484-019-00001-w},
  eprint = {1810.08584}, archivePrefix = {arXiv}
}

@article{egger2021warm,
  author = {Egger, Daniel J. and Mare{\v{c}}ek, Jakub and Woerner, Stefan},
  title = {Warm-starting quantum optimization},
  journal = {Quantum}, volume = {5}, pages = {479}, year = {2021},
  doi = {10.22331/q-2021-06-17-479},
  eprint = {2009.10095}, archivePrefix = {arXiv}
}

@article{cherrat2023,
  author = {Cherrat, El Amine and Raj, Snehal and Kerenidis, Iordanis and Shekhar, Abhishek and Wood, Ben and Dee, Jon and Chakrabarti, Shouvanik and Chen, Richard and Herman, Dylan and Hu, Shaohan and Minssen, Pierre and Shaydulin, Ruslan and Sun, Yue and Yalovetzky, Romina and Pistoia, Marco},
  title = {Quantum deep hedging},
  journal = {Quantum}, volume = {7}, pages = {1191}, year = {2023},
  doi = {10.22331/q-2023-11-29-1191},
  eprint = {2303.16585}, archivePrefix = {arXiv}
}

@article{orus2019,
  author = {Or{\'u}s, Rom{\'a}n and Mugel, Samuel and Lizaso, Enrique},
  title = {Forecasting financial crashes with quantum computing},
  journal = {Physical Review A},
  volume = {99}, pages = {060301}, year = {2019},
  doi = {10.1103/PhysRevA.99.060301},
  eprint = {1810.07690}, archivePrefix = {arXiv}
}

@article{tudisco2024,
  author = {Tudisco, Antonio and Volpe, Deborah and Ranieri, Giacomo and Curato, Gianbiagio and Ricossa, Davide and Graziano, Mariagrazia and Corbelletto, Davide},
  title = {Evaluating the computational advantages of the variational quantum circuit model in financial fraud detection},
  journal = {IEEE Access},
  volume = {12}, pages = {102918--102940}, year = {2024},
  doi = {10.1109/ACCESS.2024.3432312}
}

@article{rebentrost2024martingale,
  author = {Rebentrost, Patrick and Luongo, Alessandro and Cheng, Bin and Bosch, Samuel and Lloyd, Seth},
  title = {Quantum computational finance for martingale asset pricing in incomplete markets},
  journal = {Scientific Reports},
  volume = {14}, pages = {18941}, year = {2024},
  doi = {10.1038/s41598-024-68838-1}
}

@article{lim2026,
  author = {Lim, Debbie and Doriguello, Jo{\~a}o F. and Rebentrost, Patrick},
  title = {Hybrid quantum-classical algorithm for robust optimization via stochastic-gradient online learning},
  journal = {Quantum Machine Intelligence},
  volume = {8}, pages = {28}, year = {2026},
  doi = {10.1007/s42484-026-00363-y},
  eprint = {2304.02262}, archivePrefix = {arXiv}
}

@inproceedings{brandao2019,
  author = {Brand{\~a}o, Fernando G. S. L. and Kalev, Amir and Li, Tongyang and Lin, Cedric Yen-Yu and Svore, Krysta M. and Wu, Xiaodi},
  title = {Quantum {SDP} solvers: Large speed-ups, optimality, and applications to quantum learning},
  booktitle = {46th International Colloquium on Automata, Languages, and Programming (ICALP 2019)},
  series = {Leibniz International Proceedings in Informatics},
  volume = {132}, pages = {1--14}, year = {2019}, note = {Article 27},
  publisher = {Schloss Dagstuhl--Leibniz-Zentrum f{\"u}r Informatik},
  address = {Dagstuhl, Germany},
  doi = {10.4230/LIPIcs.ICALP.2019.27},
  eprint = {1710.02581}, archivePrefix = {arXiv}
}

@article{brandao2022,
  author = {Brand{\~a}o, Fernando G. S. L. and Kueng, Richard and Stilck Fran{\c{c}}a, Daniel},
  title = {Faster quantum and classical {SDP} approximations for quadratic binary optimization},
  journal = {Quantum}, volume = {6}, pages = {625}, year = {2022},
  doi = {10.22331/q-2022-01-20-625},
  eprint = {1909.04613}, archivePrefix = {arXiv}
}

@misc{henze2025,
  author = {Henze, Fabian and Tran, Viet and Ostermann, Birte and Kueng, Richard and de Wolff, Timo and Gross, David},
  title = {Solving quadratic binary optimization problems using quantum {SDP} methods: Non-asymptotic running time analysis},
  year = {2025},
  howpublished = {arXiv preprint},
  eprint = {2502.15426}, archivePrefix = {arXiv},
  doi = {10.48550/arXiv.2502.15426},
  url = {https://arxiv.org/abs/2502.15426}
}

@article{chakrabarti2021,
  author = {Chakrabarti, Shouvanik and Krishnakumar, Rajiv and Mazzola, Guglielmo and Stamatopoulos, Nikitas and Woerner, Stefan and Zeng, William J.},
  title = {A threshold for quantum advantage in derivative pricing},
  journal = {Quantum}, volume = {5}, pages = {463}, year = {2021},
  doi = {10.22331/q-2021-06-01-463},
  eprint = {2012.03819}, archivePrefix = {arXiv}
}
\end{document}